\documentclass[10pt,letterpaper,twocolumn]{article}

\usepackage[textwidth=6.5in,textheight=9in,centering,headheight=14pt,headsep=18pt]{geometry}
\usepackage{tgpagella}
\usepackage{mathpazo}
\usepackage{helvet}
\usepackage{courier}
\usepackage[T1]{fontenc}
\usepackage[utf8]{inputenc}
\usepackage[hyphens]{url}
\usepackage{graphicx}
\usepackage{authblk}
\usepackage{natbib}
\usepackage{caption}
\usepackage{placeins}
\usepackage[nospread,noshrink]{flushend}
\usepackage{booktabs}
\usepackage{amsfonts}
\usepackage{nicefrac}
\usepackage{microtype}
\usepackage{array}
\usepackage{tabularx}
\usepackage{enumitem}
\usepackage{pifont}
\usepackage{makecell}
\usepackage{multirow}
\usepackage{amsmath}
\usepackage{xspace}
\usepackage{fontawesome}
\usepackage[table]{xcolor}
\usepackage{tikz}
\usetikzlibrary{arrows.meta,positioning}
\usepackage{tcolorbox}
\tcbuselibrary{skins,breakable}
\definecolor{kindofgreen}{RGB}{139,191,170}
\colorlet{promptexplorer}{kindofgreen}
\newtcolorbox{promptbox}[3][Prompt]{
  breakable,
  enhanced jigsaw,
  pad at break*=2mm,
  colback=#2!10!white,
  arc=5pt,
  boxrule=0.5pt,
  left=2mm,
  right=2mm,
  fonttitle=\bfseries,
  coltitle=black,
  title={#1},
  before upper={\small\frenchspacing},
  colframe=#2,
  label=#3,
}
\usepackage{fancyhdr}
\usepackage[colorlinks=true,linkcolor=blue,citecolor=blue,urlcolor=blue]{hyperref}

\newcommand{\boardgamedigitization}{%
  \begingroup
  \setbox0=\hbox{\includegraphics[height=1.035em]{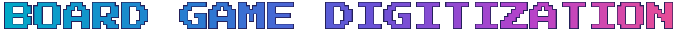}}%
  \leavevmode
  \raisebox{-.275em}{%
    \rlap{%
      \pdfliteral direct{3 Tr}%
      \resizebox{\wd0}{\ht0}{\normalfont Board Game Digitization}%
      \pdfliteral direct{0 Tr}%
    }%
    \box0
  }%
  \endgroup
}
\newcommand{\bench}{\textsc{Bg-100}\xspace}
\newcommand{\test}{\textsc{Bg-Diver}\xspace}
\newcommand{\codeurl}{https://github.com/NineAbyss/BG-100}
\newcommand{\dataseturl}{https://github.com/NineAbyss/BG-100}
\newcommand{\BG}{\textsc{BG-100}\xspace}

\newcommand{\repairRFBefore}{23.9}
\newcommand{\repairRFAfter}{59.4}
\newcommand{\repairRFChange}{35.6}
\newcommand{\repairETRBefore}{22.1}
\newcommand{\repairETRAfter}{55.8}
\newcommand{\repairCTABefore}{99.4}
\newcommand{\repairCTAAfter}{84.4}

\makeatletter
\newcommand{\appendixcontents}{%
  \begingroup
  \small
  \renewcommand*\numberline[1]{\makebox[1.5em][l]{##1}}%
  \renewcommand*\l@section[2]{%
    \noindent\hangindent=1.5em\hangafter=1
    ##1\nobreak\dotfill\nobreak\makebox[2em][r]{##2}\par}
  \@starttoc{apc}%
  \endgroup}
\newcommand{\enableappendixcontents}{%
  \let\arxivoriginaladdcontentsline\addcontentsline
  \renewcommand{\addcontentsline}[3]{%
    \arxivoriginaladdcontentsline{##1}{##2}{##3}%
    \def\appendixentrytype{##2}%
    \def\appendixsectiontype{section}%
    \ifx\appendixentrytype\appendixsectiontype
      \addtocontents{apc}{%
        \protect\contentsline{##2}{##3}{\thepage}{\@currentHref}}%
    \fi}}
\makeatother

\hypersetup{
  pdftitle={Beyond Code Generation: Evaluating LLM Agents’ Software Engineering Capabilities via Board Game Digitization},
  pdfauthor={Peisong Wang, Aochuan Chen, Fangwen Mu, Zhitao Wang, Zinan Zheng, Heng Chang, Jun Zhou, Long Wang, Jia Li}
}
\title{\raggedright\Large\bfseries
  Beyond Code Generation: Evaluating LLM Agents’\\Software Engineering Capabilities\\
  via \boardgamedigitization\par}

\DeclareRobustCommand{\artifactlinks}{%
  \href{\codeurl}{\faGithub\ Code}
  \quad
  \href{\dataseturl}{%
    \raisebox{-0.15\height}{\includegraphics[height=1.1em]{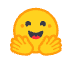}}\ Dataset}
}

\author[ ]{Peisong Wang$^1$\thanks{\protect\hypertarget{Hfootnote.1}{}Equal contribution.}}
\author[ ]{Aochuan Chen$^{1*}$}
\author[ ]{Fangwen Mu$^2$}
\author[ ]{Zhitao Wang$^2$}
\author[ ]{Zinan Zheng$^1$}
\author[ ]{\\Heng Chang$^3$}
\author[ ]{Jun Zhou$^2$}
\author[ ]{Long Wang$^2$\thanks{\protect\hypertarget{Hfootnote.2}{}Correspondence to: Long Wang \textless\href{mailto:oliverlwang@tencent.com}{oliverlwang@tencent.com}\textgreater\ and Jia Li \textless\href{mailto:jialee@hkust-gz.edu.cn}{jialee@hkust-gz.edu.cn}\textgreater.}}
\author[ ]{Jia Li$^{1,\dagger}$}

\affil[ ]{%
  $^1$The Hong Kong University of Science and Technology (Guangzhou)\protect\\
  \protect\Affilfont $^2$WeChat Pay, Tencent \quad $^3$Tsinghua University
}
\affil[ ]{\protect\artifactlinks}

\renewcommand\Affilfont{\normalfont\normalsize}
\makeatletter
\let\maketitle\AB@maketitle
\def\@maketitle{%
  \newpage
  \null
  \vskip 1em%
  \begin{center}%
    \let\footnote\thanks
    {\LARGE\@title\par}%
    \vskip 1em%
    {\large
      \lineskip .5em%
      \begin{tabular}[t]{c}%
        \@author
      \end{tabular}\par}%
  \end{center}%
  \par
  \vskip 1em%
}
\makeatother
\date{}

\begin{document}
\raggedbottom

\maketitle
\thispagestyle{fancy}

\begin{abstract}
Evaluating whether LLM coding agents can build complete, stateful software
systems from dense written specifications remains a critical challenge in
software engineering.
Existing coding benchmarks primarily focus on short-program synthesis or
repository repair, leaving open how faithfully agents implement
interdependent rules that only interact over long execution histories.
Systematically testing such interactions is also difficult because
untargeted execution rarely reaches deep, rule-specific states.
To address these challenges, our key idea is to use board game
digitization with a non-visual interface to isolate executable rule logic
and verify implementations via deterministic differential replay over
rule-targeted histories.
To this end, we introduce \textbf{BG-100}, a benchmark requiring coding
agents to turn the written rules of 100 board games into non-visual Python
engines, alongside \textbf{BG-DIVER}, a rule-directed test generator that
uses an LLM to guide gameplay toward specific rule preconditions and
construct replayable test vectors.
By replaying identical action sequences on submitted and verified
reference engines, this framework enables reproducible, fine-grained
verification of multi-turn rule interactions, quantified by Rule Fidelity,
while reaching deep game states that untargeted exploration fails to
cover.
Across five random seeds, BG-DIVER covers 88.2\% of rule requirements on
average, compared to 49.6\% for untargeted exploration.
Evaluating five models on 9,624 hidden tests, GPT-6.1 Sol achieves the
highest mean Rule Fidelity (31.45/100) and a 16.0\% full-suite pass rate,
with interface violations being the most common first failure for every
model.

\end{abstract}

\section{Introduction}
\label{sec:introduction}

\begin{figure}[t]
  \centering
  \includegraphics[width=\columnwidth]{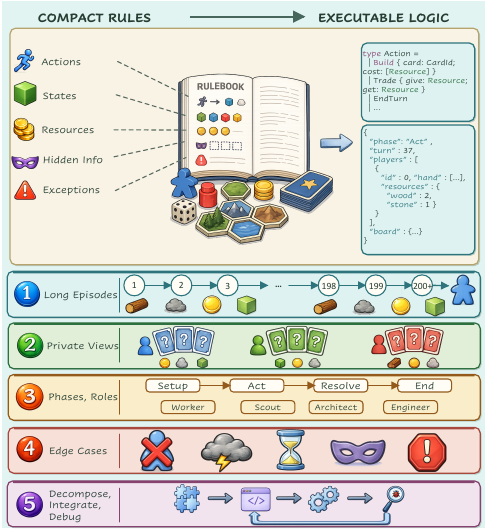}
  \caption{Overview of board game digitization and its challenges for coding agents.}
  \label{fig:intro}
\end{figure}
Coding has become a central capability of LLM agents, and its evaluation is expanding from isolated functions toward complete software artifacts. HumanEval~\citep{chen2021evaluating} and MBPP~\citep{austin2021program} isolate short programs behind compact interfaces; SWE-bench~\citep{jimenez2024swe} asks agents to repair real repositories; and ProgramBench~\citep{yang2026programbench} evaluates holistic reconstruction from documentation and an execute-only reference program.

Complete systems must enforce interacting rules across long executions.
Financial, insurance, commerce, and administrative systems combine action
legality, state invariants, role-dependent information, resource settlement,
and exception precedence; failures may emerge only after several legal
operations. Evaluating this capability requires translating dense
specifications into executable multi-actor state machines and testing their
behavior across long trajectories. This task complements existing coding
benchmark settings. Enterprise systems are difficult to benchmark because
specifications, traces, and reference implementations may be proprietary,
and behavioral oracles are costly to build. We seek a controlled
domain supporting auditable evaluation of complex rule interactions.

Games provide explicit rules and quantifiable outcomes~\citep{juul2003game}. Recent benchmarks
evaluate rendered browser games and game-engine
projects~\citep{zhang2026webgamebench,luo2026gamecraft,chen2026gamexpert}.
Despite this progress, we identify three limitations for using game development as a coding benchmark. First, the evaluation target is a composite player-facing artifact whose assessed quality spans gameplay logic, controls, interfaces, layout, rendering, audiovisual presentation, and player experience. Aggregate performance on this target provides ambiguous evidence about rule implementation. Second, the execution coverage centers on bounded interactions, leaving consistency across complete, long-horizon, multi-actor executions unmeasured. Third, the evaluation oracle remains noisy. Generated-game labels often depend on multimodal or human judgment, which is not perfectly reproducible. On WebGameBench's~\citep{zhang2026webgamebench} human-reviewed subset, the strongest evaluator achieves 85.0\% accuracy and 82.9\% macro-F1 for binary usable/unusable labels, but only 50.0\% accuracy and 50.5\% macro-F1 for exact three-way labels.

Board games offer a controlled testbed for stress-testing coding agents
on rule-dense system implementation. As illustrated in
Figure~\ref{fig:intro}, their explicit rules require implementations to
preserve consistency across long executions, isolate private information,
coordinate phases and roles, and handle edge cases. These
interacting requirements pose a sustained development task involving
decomposition, integration, and debugging.
We therefore introduce \bench, a benchmark requiring coding agents to
implement playable non-visual multi-actor engines from frozen
specification packages.

Compared with the benchmarks discussed above, we introduce \bench with three core design improvements:
\textbf{First, an isolated implementation target.} Each case provides a frozen, rule-dense game specification package and requires a playable non-visual multi-actor engine with a specified interface. Evaluation therefore centers on executable rule correctness.
\textbf{Second, broad and long-horizon system construction.}
Tasks require maintaining invariants and resource accounting across long
executions, isolating player-specific information, composing phases and
roles, and handling invalid actions and exceptions. Implementing these
interacting rules requires sustained decomposition, integration, and
diagnosis of cross-rule failures.
\textbf{Third, a deterministic behavioral oracle.}  \test uses rule-guided, fuzzing-inspired exploration to generate targeted test vectors that reach rule preconditions. These vectors are replayed on submitted and reference engines under identical setups and action sequences, with deterministic differential checks comparing their observable behavior.

Our evaluation addresses three research questions.
\textbf{RQ1 (Implementation fidelity):}
How faithfully do coding agents translate rule-dense game
specifications into executable engines?
\textbf{RQ2 (Execution failures):}
Where do submitted engines first diverge from prescribed behavior?
\textbf{RQ3 (Rule-level diagnosis):}
What does minimal repair of upstream errors reveal about
target evaluability and rule conformance?

Across five models using Claude Code, GPT-6.1 Sol achieves the highest
mean RF of 31.45/100 and a Full-Suite Pass Rate of 16.0\%.
Interface violations form the largest first-observed failure class
for every model. On the fixed diagnostic cohort, minimal upstream
repair increases target evaluability from \repairETRBefore\% to
\repairETRAfter\%. Conditional target accuracy is \repairCTAAfter\%
after repair, with termination showing the lowest accuracy among the
seven rule categories (72.1\%). The diagnosis thus identifies both
limited target evaluability and rule errors within the evaluable subset.

Our contributions are threefold:
\begin{itemize}[leftmargin=*,itemsep=1pt,topsep=3pt]
    \item We introduce \bench, a benchmark dataset comprising 100 curated,
rule-dense board-game implementation tasks spanning diverse mechanics
and multi-actor interactions. Each task provides a specification package
and is paired with a qualified reference engine and hidden behavioral
tests, enabling reproducible evaluation of complete software systems.
We define Rule Fidelity (RF) to measure conformance to the tested
obligations across prescribed execution histories using deterministic
trace-level differential evaluation.

\item We introduce \test to construct targeted, replayable
tests from explicit rule obligations.
  \item We evaluate five models on \BG and analyze implementation fidelity,
    first-observed execution failures, and rule-level behavior through
    minimal upstream repair and target diagnosis.
\end{itemize}

\begin{figure*}[t!]
  \centering
  \includegraphics[width=\textwidth]{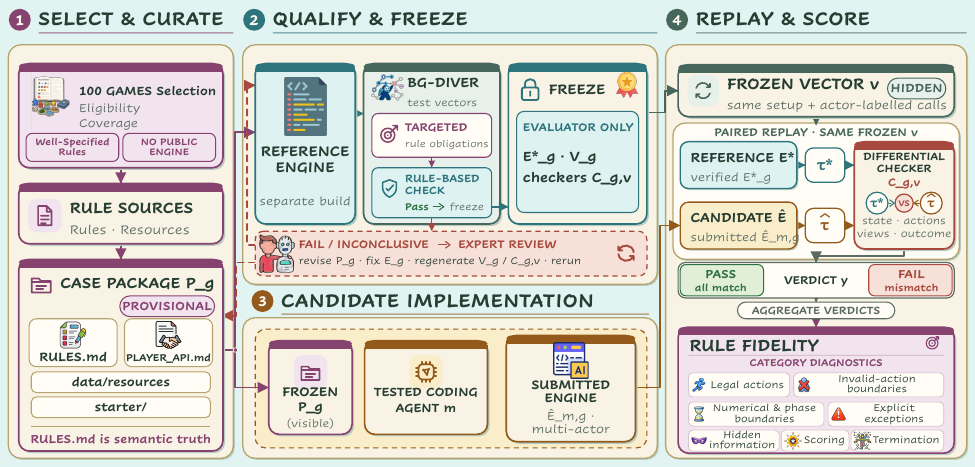}
\caption{\textbf{Construction and evaluation pipeline of \BG.}
Expert review and \test validation precede the joint freeze of
specification packages, reference engines, test vectors, and checkers.
Agents receive only the specification packages; hidden differential
evaluation against the reference engines yields Rule Fidelity.}
  \label{fig:overview}
\end{figure*}

\section{Related Work}
\label{sec:related-work}

\paragraph{Coding and software engineering benchmarks.}
HumanEval and MBPP evaluate short-program synthesis, while
SWE-bench evaluates repository repair~\citep{chen2021evaluating,
austin2021program,jimenez2024swe}.
ProgramBench and RepoGenesis extend evaluation to whole programs
and repositories~\citep{yang2026programbench,peng2026repogenesis},
while SWE-EVO and SlopCodeBench examine successive development
tasks~\citep{le2025sweevo,orlanski2026slopcodebench}.
\BG focuses on implementing dense external specifications as
complete multi-actor engines.

\paragraph{Game-based evaluation.}
GameBench and BALROG evaluate gameplay within supplied
engines~\citep{costarelli2024gamebench,paglieri2025balrog},
while BoardgameQA and RuleArena assess reasoning over textual
rules~\citep{kazemi2023boardgameqa,zhou2025rulearena}.
\BG instead evaluates agents' rule implementation through
executable behavior.

\paragraph{Game construction benchmarks.}
Boardwalk~\citep{becker2025boardwalk} evaluates board-game implementations through manual
play.
WebGameBench and GameCraft-Bench assess browser games and
game-engine projects, respectively~\citep{zhang2026webgamebench,
luo2026gamecraft}.
GameDevBench~\citep{chi2026gamedevbench} evaluates 333 tutorial-derived Godot development
tasks involving multimodal assets using deterministic unit
tests.
GameXpert-Bench~\citep{chen2026gamexpert} covers generation, repair, and optimization,
with deterministic behavioral probes in its GameFix
track.
\BG isolates rule implementation through a non-visual interface
and applies deterministic differential tests across long,
rule-targeted execution histories.

\section{Benchmark Construction}
\label{sec:construction}
\BG comprises 100 board-game implementation tasks, each with a curated
specification package and hidden behavioral tests.
Figure~\ref{fig:overview} summarizes specification and reference-engine
construction, \test-based test construction and validation, and
Rule Fidelity (RF) evaluation of agent submissions.

\subsection{Task Definition}
\label{sec:task-definition}

Let $\mathcal{G}$ denote the games in \BG. For each game
$g\in\mathcal{G}$, a coding agent $m$ receives a specification
package $\mathcal{P}_g$ and produces a complete, non-visual,
multi-actor Python engine:
\begin{equation}
  \widehat{E}_{m,g}=m(\mathcal{P}_g).
  \label{eq:case-package}
\end{equation}
The engine must implement the in-scope rules through the prescribed
action and state interface. Reference engines and hidden test
vectors are withheld from the agent.

\subsection{Game Selection and Specification Construction}
\label{sec:case-package-curation}

\paragraph{Game selection.}
We form the candidate pool from the top 500 games in the overall ranking of
BoardGameGeek (BGG)\footnote{BGG is one of the world's largest online
board-game databases and communities (\url{https://boardgamegeek.com}).
We use BGG to obtain game rankings and game-rule complexity ratings based
on community votes. We recreate the rulebooks, game assets, and other
benchmark-construction materials based on each game's rules.} at the time
of collection.
Eligible games must have rules that determine the state and legal-action
set, turn and phase progression under player choices and random events,
and terminal conditions and outcomes. Eligible games also require
unambiguous rules and complete materials for the in-scope action space.
We also exclude games for which we identify a publicly available, rule-complete engine source code or digital implementation through sources such as GitHub. This exclusion aims to reduce the risk of data contamination from publicly available game implementations.

From the eligible pool, we select 100 games, prioritizing coverage of
cooperative play, asymmetric conflict,
area control, deck-building, engine-building, and spatial planning.
Appendix~\ref{app:benchmark-composition} reports additional selection details
and the resulting complexity distribution and mechanical coverage.

\paragraph{Specification package construction.}
For each game, human experts consolidate the rules and reconstruct the
supporting game data into a provisional specification package.
\texttt{RULES.md} specifies setup, legal behavior, phase progression,
scoring, termination, information visibility, and scoped clarifications.
\texttt{PLAYER\_API.md} defines the callable interface, action and state
schemas, player-visible observations, determinism, and error semantics.
Tables in \texttt{resources/} supply the structured game content;
for a card-based game, these include card attributes, costs, and effects.
The \texttt{starter/} skeleton fixes package exports and the callable
surface, leaving rule transitions to the agent.

\paragraph{Reference implementation.}
Human experts and Claude Code~\cite{anthropic2025claudecode}, configured with GPT 6 Astra~\cite{openai2026astra}, implement
a separate reference engine from the provisional specification package.
This implementation makes gaps in the specification concrete: missing
rules, ambiguous conditions, inconsistent game data, and underspecified
interface behavior must be resolved to obtain executable transitions.
Experts revisit the source rules, revise the affected specification package artifacts,
and update the reference engine. These artifacts then enter
the targeted testing and validation process described below.

\subsection{\test: Test Construction and Validation}
\label{sec:bg-diver}

\begin{figure}[t!]
  \centering
  \includegraphics[width=\columnwidth]{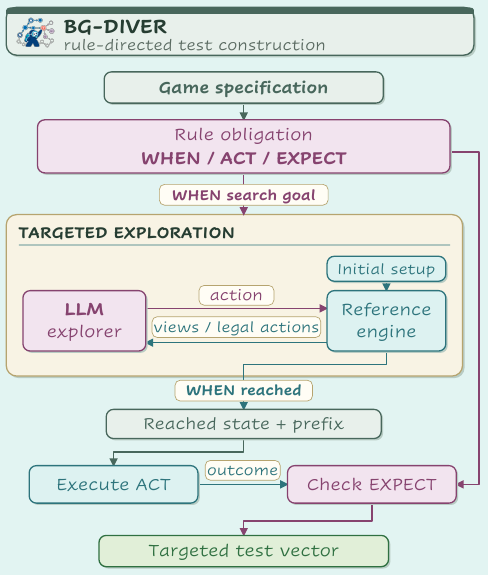}
  \caption{\textbf{Rule-directed test construction with \test.}
  \textsc{When} guides exploration to the required situation.
  The prescribed \textsc{Act} is then executed and its outcome checked
  against the rule-derived \textsc{Expect}, producing a targeted test vector.}
  \label{fig:bg-diver}
\end{figure}

\test is an LLM-assisted workflow for constructing targeted behavioral
tests and checking the provisional reference engine against source rules.
It takes a provisional specification package and reference engine, and
produces replayable test vectors with rule-checking evidence.
Its central task is to reach the situation in which a rule applies, execute
the behavior under test, and establish whether the observed result satisfies
that rule. Figure~\ref{fig:bg-diver} summarizes the
workflow; Appendix~\ref{app:bg-diver-case-study} follows one concrete example.

\paragraph{Rule obligations.}
We organize requirements from the rules, interface specification, and game
resources into source-linked obligations. Each obligation specifies
\textsc{When}, the precondition to establish;
\textsc{Act}, the target operation; and
\textsc{Expect}, the required effect or rejection.
These components separate finding a suitable game situation from judging
the behavior exercised there.
Each obligation receives one primary category according to
\textsc{Expect}: legal actions, invalid-action boundaries, numerical and
phase boundaries, explicit exceptions, hidden information, scoring,
or termination.

\paragraph{Targeted exploration and vector construction.}
Exploration starts from a rule-prescribed initial setup. The LLM receives
a rule-directed search objective, player observations, and advertised legal
actions, and chooses an action. Appendix~\ref{app:bg-diver-prompts} gives
the prompt template. The runtime executes the choice and records
observations before the next decision.
The \emph{prefix} is the complete public-action sequence preceding
the target. An executable condition check establishes whether the
required situation has been reached. The vector-authoring code then
selects \textsc{Act}, including a prescribed invalid operation for
a rejection test. The vector stores the initial setup, with fixed
randomness where applicable, prefix checkpoints, target, acceptance
or rejection, and the target's pre- and post-execution player surfaces:
legal actions, per-player observations, terminal status, and winners.

\paragraph{Test validation.}
We check both whether the recorded reference behavior follows the
source rules and whether each test can be reproduced.
Rule-derived assertions check the precondition and the required
effect of the target action, including unchanged state when
rejection is required.
Separate audit scripts apply these assertions to the recorded
observations. We also deliberately alter rule-relevant evidence
to check that the assertions detect the resulting violations.
Finally, a fresh reference instance replays the same setup,
complete prefix, and target, and must reproduce all saved
checkpoints and outcomes.
Rule checks assess conformance to the tested requirements;
replay checks establish reproducibility.

\paragraph{Expert validation and artifact freeze.}
Check failures and evidence requiring adjudication trigger review of the source rule,
specification, reference behavior, vector, and checking logic.
Construction agents revise the affected artifacts, with expert adjudication
of ambiguous rule requirements, and rerun the affected checks.
After validation, we jointly freeze the specification package, reference
engine, test vectors, checkers, scoring manifest, and replay settings
before candidate evaluation.
Appendix~\ref{app:evaluation-validity} specifies separate audit protocols
for obligation coverage, verdict reliability, and rule-defect detection.

Across 100 games, BG-DIVER produces 9,624 test vectors. Appendix~\ref{app:test-vector-prefixes} reports detailed test-vector statistics and prefix-length distributions.
\subsection{Submission Evaluation and Rule Fidelity}
\label{sec:evaluation-methodology}

\paragraph{Differential evaluation.}
For each frozen hidden vector $v$, we replay the same setup and action
sequence on the original, unmodified submission and the qualified
reference engine. A deterministic checker compares interface-defined
behavior at every prescribed checkpoint, including the prefix and target.
We set $b_{m,g,v}=1$ only if all checks pass, and $0$ otherwise;
initialization, execution, and interface failures also yield $0$.
Main-table RF uses the original submissions.
Section~\ref{sec:prefix-repair-diagnosis} evaluates diagnostic source copies.

\paragraph{Rule Fidelity.}
RF measures conformance across the frozen behavioral tests. Let
$\mathcal{V}_g$ contain the test vectors for game $g$, and let $w_{g,v}$
be each vector's fixed, nonnegative scoring weight. We compute the
fraction of vector weight passed within each game, then average equally
across games:
\begin{align}
  \mathrm{RF}_g(m)
    &= 100\,
       \frac{\sum_{v\in\mathcal{V}_g}w_{g,v}b_{m,g,v}}
            {\sum_{v\in\mathcal{V}_g}w_{g,v}},
       \label{eq:game-rule-fidelity}\\
  \mathrm{RF}(m)
    &= \frac{1}{|\mathcal{G}|}
       \sum_{g\in\mathcal{G}} \mathrm{RF}_g(m).
       \label{eq:rule-fidelity}
\end{align}
RF uses a 0--100 scale. The scoring manifest fixes the vector weights
before candidate evaluation.
\providecommand{\best}{\cellcolor[HTML]{B8E7E1}}
\providecommand{\second}{\cellcolor[HTML]{D4FAFC}}
\providecommand{\tablemodellogo}[2]{%
  \raisebox{-0.16em}{%
    \includegraphics[height=1.05em,keepaspectratio]{figures/logos/#1}%
  }%
  \hspace{0.28em}#2%
}
\providecommand{\rfcategoryheader}[1]{%
  \parbox[c][3.5\baselineskip][c]{\linewidth}{%
    \centering\bfseries #1%
  }%
}
\providecommand{\rfscore}[2]{%
  \parbox[c][2.5\baselineskip][c]{\linewidth}{%
    \centering #1\\$\pm$\,#2%
  }%
}
\definecolor{TableStripe}{HTML}{F1F4F7}

\begin{table*}[t]
  \centering
  \fontsize{10}{12}\selectfont
  \setlength{\tabcolsep}{0.5pt}
  \renewcommand{\arraystretch}{1.12}
  \renewcommand{\rfcategoryheader}[1]{%
    \parbox[c][3.5\baselineskip][c]{\linewidth}{%
      \centering\fontsize{9}{11}\selectfont\bfseries #1%
    }%
  }
  \caption{\textbf{Main results on \BG.}
    Mean $\pm$ population SD across five rounds of 100 games.
    Scores use a 0--100 scale and equal weight per applicable game.
    Category columns report vector pass rates; RF uses frozen
    vector weights. Full-Suite Pass Rate counts submissions passing every
    vector. Appendix~\ref{app:empirical-scores} gives the aggregation details.}
  \label{tab:main-results}

  \begin{tabularx}{\textwidth}{@{}l
    >{\hsize=0.95\hsize\linewidth=\hsize\centering\arraybackslash}X
    >{\hsize=1.23\hsize\linewidth=\hsize\centering\arraybackslash}X
    >{\hsize=0.95\hsize\linewidth=\hsize\centering\arraybackslash}X
    >{\hsize=0.90\hsize\linewidth=\hsize\centering\arraybackslash}X
    *{2}{>{\hsize=0.90\hsize\linewidth=\hsize\centering\arraybackslash}X}
    >{\hsize=1.43\hsize\linewidth=\hsize\centering\arraybackslash}X
    @{\hspace{4pt}}
    >{\hsize=0.75\hsize\linewidth=\hsize\centering\arraybackslash}X
    >{\hsize=0.99\hsize\linewidth=\hsize\centering\arraybackslash}X@{}}
    \toprule
    \textbf{Model}
      & \rfcategoryheader{Action\\Legality}
      & \rfcategoryheader{Rule\\Constraint\\Rejection}
      & \rfcategoryheader{Num./\\Phase\\Bounds.}
      & \rfcategoryheader{Explicit\\Except.}
      & \rfcategoryheader{Hidden\\Info.}
      & \rfcategoryheader{Scoring}
      & \rfcategoryheader{Termination}
      & \rfcategoryheader{RF}
      & \rfcategoryheader{Full-Suite\\Pass Rate} \\
    \midrule
    \tablemodellogo{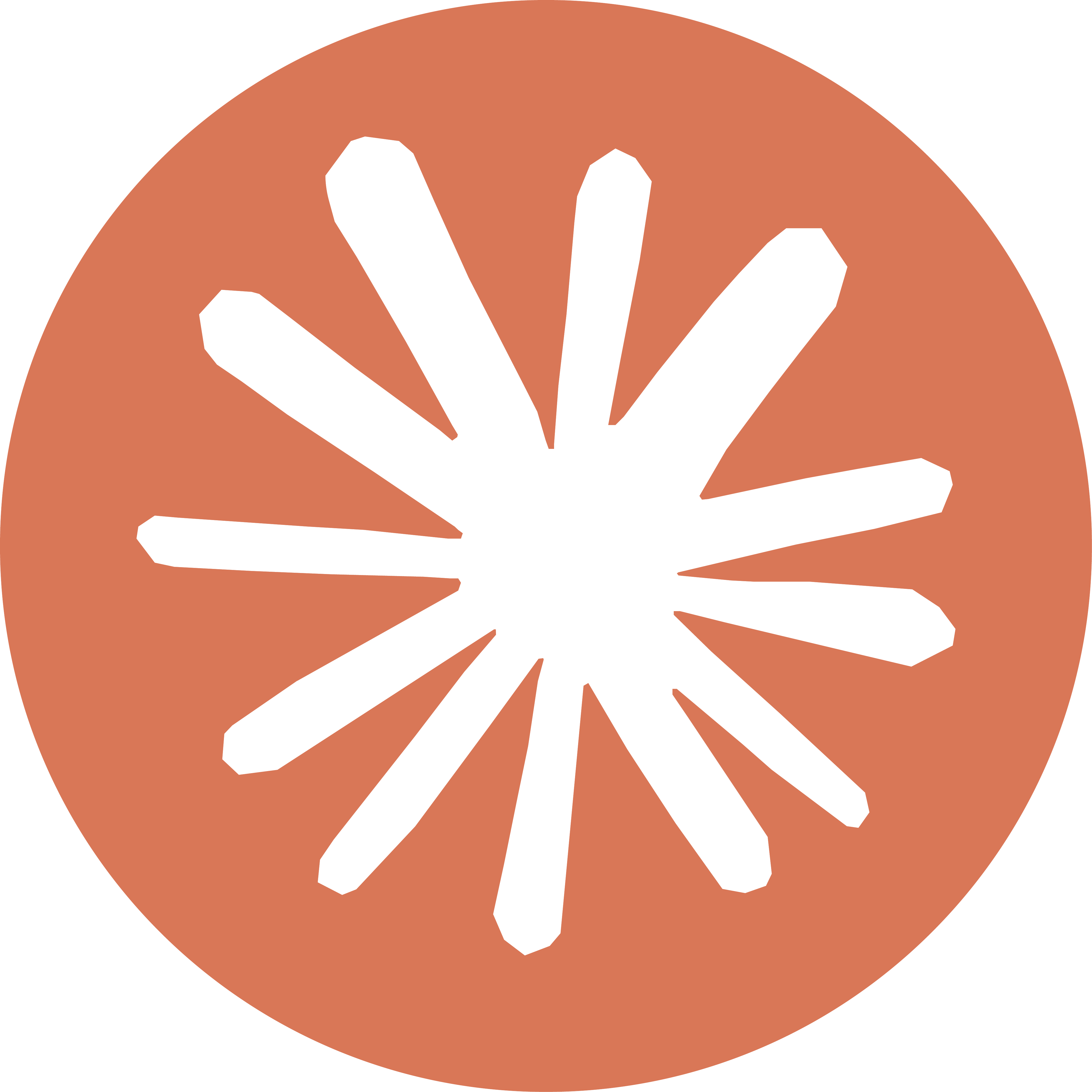}{Claude-Opus-5.5}
      & \rfscore{28.3}{0.0} & \rfscore{33.6}{0.3} & \rfscore{23.3}{0.3} & \rfscore{48.1}{0.0} & \rfscore{34.0}{0.0} & \rfscore{22.6}{0.2} & \rfscore{12.9}{0.9} & \rfscore{25.2}{0.2} & \rfscore{7.2}{0.4} \\
    \rowcolor{TableStripe}
    \cellcolor{TableStripe}\tablemodellogo{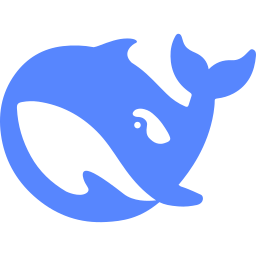}{DeepSeek-V4.1-Flash}
      & \cellcolor{TableStripe}\rfscore{27.8}{1.2} & \cellcolor{TableStripe}\rfscore{35.7}{1.1} & \cellcolor{TableStripe}\rfscore{25.6}{1.5} & \cellcolor{TableStripe}\rfscore{44.1}{1.9} & \cellcolor{TableStripe}\rfscore{33.9}{2.2} & \cellcolor{TableStripe}\rfscore{17.0}{1.9} & \cellcolor{TableStripe}\rfscore{19.6}{3.8} & \cellcolor{TableStripe}\rfscore{26.9}{1.3} & \cellcolor{TableStripe}\rfscore{10.4}{1.2} \\
    \tablemodellogo{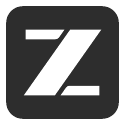}{GLM-5.3-Flash}
      & \rfscore{23.1}{2.0} & \rfscore{28.2}{1.1} & \rfscore{20.6}{0.7} & \rfscore{18.0}{9.6} & \rfscore{28.8}{1.1} & \rfscore{15.6}{0.3} & \rfscore{16.4}{1.3} & \rfscore{21.6}{0.9} & \rfscore{8.2}{1.5} \\
    \rowcolor{TableStripe}
    \cellcolor{TableStripe}\tablemodellogo{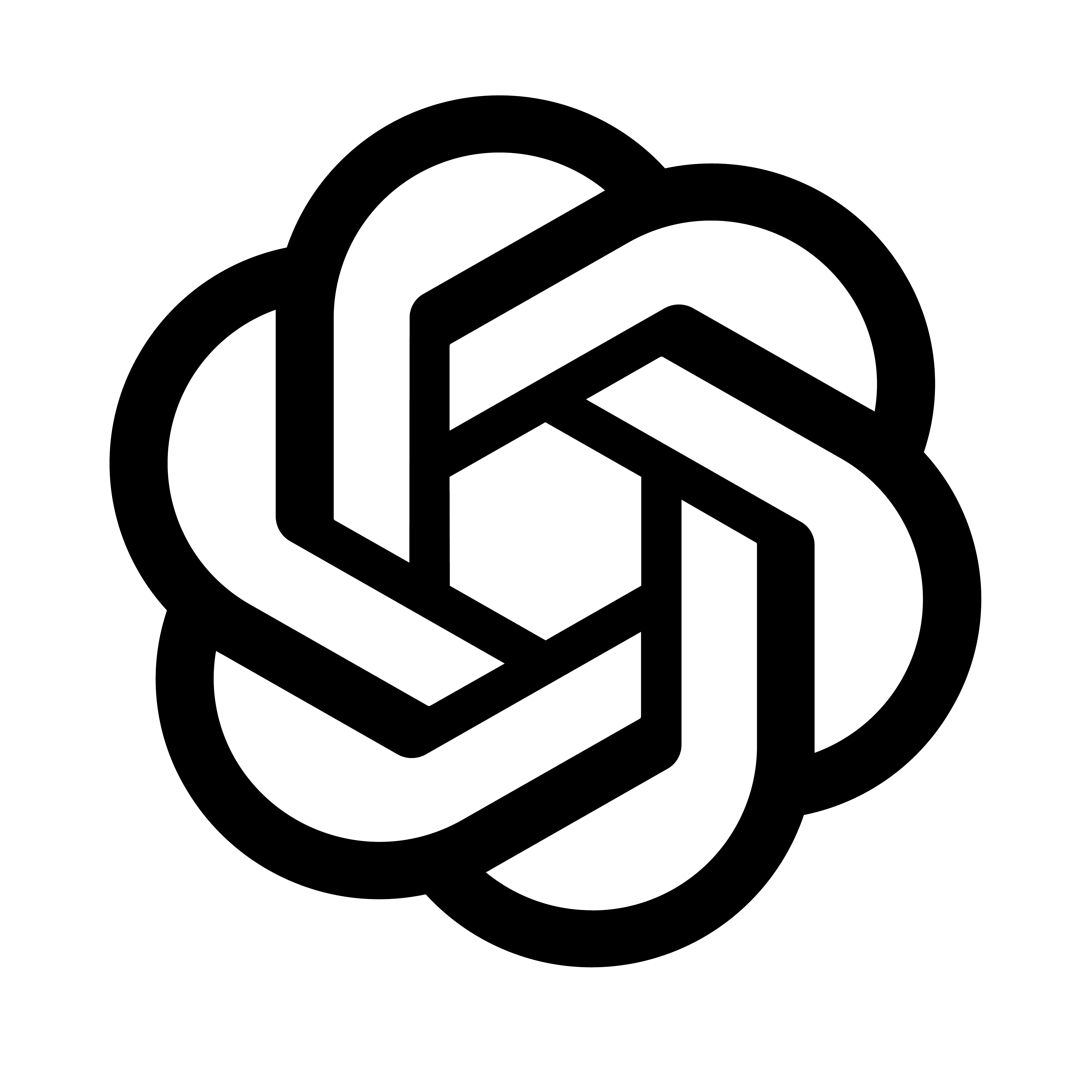}{GPT-6.1 Sol}
      & \cellcolor{TableStripe}\rfscore{33.5}{0.8} & \cellcolor{TableStripe}\rfscore{39.3}{0.7} & \cellcolor{TableStripe}\rfscore{29.7}{0.3} & \cellcolor{TableStripe}\rfscore{59.3}{0.0} & \cellcolor{TableStripe}\rfscore{43.3}{1.6} & \cellcolor{TableStripe}\rfscore{26.5}{0.0} & \cellcolor{TableStripe}\rfscore{22.9}{0.5} & \cellcolor{TableStripe}\rfscore{31.5}{0.5} & \cellcolor{TableStripe}\rfscore{16.0}{0.6} \\
    \tablemodellogo{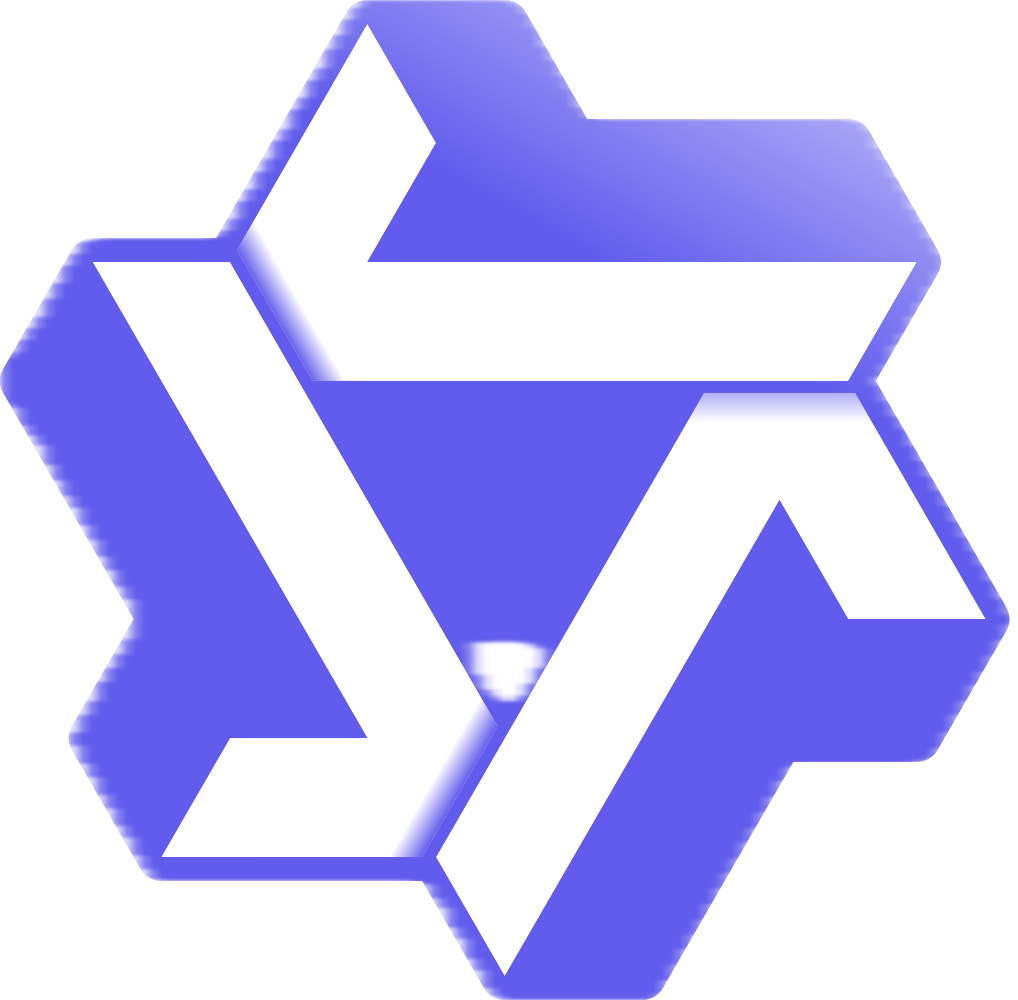}{Qwen3.8-Flash}
      & \rfscore{22.0}{1.8} & \rfscore{24.8}{1.9} & \rfscore{19.0}{0.9} & \rfscore{36.4}{5.3} & \rfscore{23.2}{2.1} & \rfscore{16.4}{1.3} & \rfscore{12.0}{3.0} & \rfscore{19.9}{1.4} & \rfscore{7.4}{1.9} \\
    \bottomrule
  \end{tabularx}
\end{table*}

\begin{table}[!b]
  \centering
  \caption{Mean coverage of 9,480 rule obligations across 100 games
  over five random seeds.}
  \label{tab:test-vector-coverage}
  \small
  \setlength{\tabcolsep}{4pt}
  \renewcommand{\arraystretch}{1.12}
  \begin{tabular*}{\columnwidth}{@{\extracolsep{\fill}}lr@{}}
    \toprule
    Method & Coverage \\
    \midrule
    \test & \textbf{88.2\%} \\
    Untargeted exploration & 49.6\% \\
    \bottomrule
  \end{tabular*}
\end{table}

\subsection{Coverage of \test}
\label{sec:coverage-validity}

Coverage measures how much of an independently adjudicated rule-obligation
registry is exercised by qualified test vectors. Its denominator is the
registry extracted from the in-scope rules independently of vector-generation
success.
For game $g$, let $\mathcal{O}_g^{\mathrm{audit}}$ be this complete registry
and $\mathcal{O}_g^{\mathrm{covered}}$ its covered obligations. We define
\begin{equation}
  \mathrm{Coverage}_g
    = \frac{|\mathcal{O}_g^{\mathrm{covered}}|}
           {|\mathcal{O}_g^{\mathrm{audit}}|}.
  \label{eq:obligation-coverage}
\end{equation}
An obligation is covered only when a qualified targeted vector establishes
\textsc{When}, executes \textsc{Act}, and checks sufficient evidence for
\textsc{Expect}. Multiple variants of one obligation do not increase its
coverage count. Unreached targets, unexecuted checkers, and insufficient
evidence remain uncovered.

Table~\ref{tab:test-vector-coverage} reports rule-obligation certification
rates across all 100 games. BG-DIVER achieves 88.21\% certification,
compared with 49.57\% for untargeted exploration, an improvement of
38.64 percentage points. This substantial gain expands the range of
rule obligations supported by test evidence, enabling broader
behavioral checking.
Appendix~\ref{app:obligation-coverage} specifies the audit records.

\section{Evaluation}
\label{sec:experiments}
\begin{figure*}[!t]
  \centering
  \begin{minipage}[c]{0.49\textwidth}
    \centering
    \parbox[c][2.55in][t]{\linewidth}{%
      \includegraphics[width=\linewidth,height=2.55in,keepaspectratio]{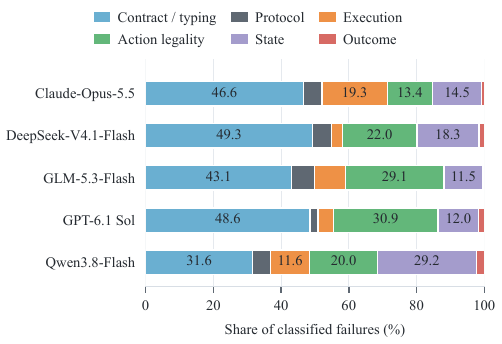}}
    \par\smallskip
    {\small (a) First-observed failure types}
  \end{minipage}\hfill
  \begin{minipage}[c]{0.49\textwidth}
    \centering
    \parbox[c][2.55in][t]{\linewidth}{%
      \includegraphics[width=\linewidth,height=2.55in,keepaspectratio]{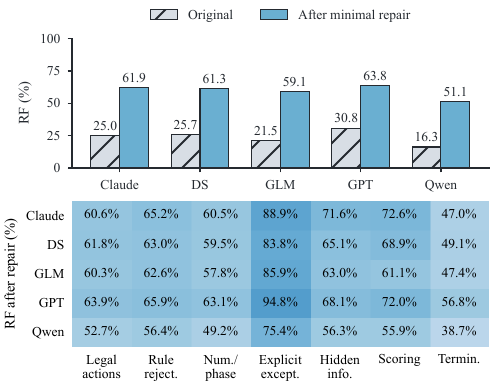}}
    \par\smallskip
    {\small (b) RF before and after prefix repair}
  \end{minipage}
  \caption{\textbf{Execution failures and rule-level diagnosis.}
  (a) Shares of classified failed vectors within each model (RQ2).
  (b) RF before and after minimal prefix repair, with post-repair
  category results (RQ3). The repair cohort uses one fixed submission
  for each of 100 games per model. After-repair scores aggregate
  vector-specific diagnostic copies. RF uses frozen vector weights
  and equal-game means; category means use games containing that
  category. Appendix~\ref{app:prefix-repair-diagnosis} gives the
  repair protocol.}
  \label{fig:failure-types}
\end{figure*}

We evaluate implementation fidelity (RQ1), first-observed execution
failures (RQ2), and rule-level behavior through minimal upstream repair
and target diagnosis (RQ3). Appendix~\ref{app:agent-behavior} presents
supplementary analysis of agents' development actions.

\subsection{Experimental Setup}
\label{sec:experimental-settings}

We evaluate Claude-Opus-5.5~\cite{anthropic2026opus55}, DeepSeek-V4.1-Flash~\cite{deepseek2026v41flash},
GLM-5.3-Flash~\cite{zai2026glm53flash}, GPT-6.1 Sol~\cite{openai2026gpt61sol}, and Qwen3.8-Flash~\cite{alibaba2026qwen38flash}
on the same 100 games using Claude Code~\cite{anthropic2025claudecode}.
Each model completes five evaluation rounds, producing one submission
per game per round. Each submission is evaluated through its prescribed
interface against the frozen hidden test suite.
Appendix~\ref{app:experiment-details} provides model settings,
prompts, and the run procedures.

We report Rule Fidelity (RF), category pass rates, and Full-Suite Pass Rate.
Category pass rates measure the fraction of passing vectors within each
rule category, averaged equally across applicable games.
Full-Suite Pass Rate is the percentage of submissions passing every
vector in their game's suite.
Table~\ref{tab:main-results} reports means and population standard
deviations across five rounds.
Appendix~\ref{app:empirical-scores} details the aggregation.
Appendix~\ref{app:harness-ablation} presents the supplementary Codex
harness comparison, while Appendix~\ref{app:resource-usage} reports
per-game turns, token consumption, and cost.

\subsection{Main Results (RQ1)}
\label{sec:main-results}

\paragraph{Complete delivery remains difficult.}
GPT-6.1 Sol achieves the highest mean RF of 31.45/100, while
Full-Suite Pass Rate ranges from 7.2\% to 16.0\% across models.
Even the best-performing model passes every prescribed check in
only about one in six submissions. Performance remains limited
under both metrics: the difficulty extends beyond passing an
entire suite to achieving high weighted vector-level conformance.

\paragraph{Scoring and termination expose gaps in system behavior.}
Across all five models, scoring and termination pass rates are
lower than those for action legality and rule-constraint rejection.
These checks depend on accumulated game state and completion
conditions, exposing difficulties in maintaining consistent
behavior across the game lifecycle. However, failures may arise
from either the target rule or its preceding execution.
Section~\ref{sec:execution-diagnosis} classifies the first observed
execution failures, and Section~\ref{sec:prefix-repair-diagnosis}
examines target evaluability and rule conformance through minimal
upstream repair.

\section{Understanding Agent\texorpdfstring{\\}{ }Performance}
\label{sec:analysis}

We first locate the earliest observed execution failures (RQ2), then
use minimal upstream repair to examine target evaluability and rule
conformance (RQ3).

\subsection{Execution Failures (RQ2)}
\label{sec:execution-diagnosis}
\label{sec:delivery-checks}

\paragraph{Interface violations dominate first-observed failures.}
We classify failed vectors from five models by their first observed
discrepancy. The six error types cover interface requirements
(\textsc{Contract}), reset and replay behavior (\textsc{Protocol}),
runtime failures (\textsc{Execution}), action semantics
(\textsc{Legality}), state updates (\textsc{State}), and scoring
or termination (\textsc{Outcome}). Each failed vector contributes
once. Appendix~\ref{app:failure-classification} gives the protocol.

\textsc{Contract} is the largest failure type for every model,
accounting for 31.6--49.3\% of classified failures
(Figure~\ref{fig:failure-types}(a)). Other prominent types include
\textsc{Legality} for GPT-6.1 Sol (30.9\%), \textsc{State} for
Qwen3.8-Flash (29.2\%), and \textsc{Execution} for Claude-Opus-5.5
(19.3\%). We next examine how upstream repair affects the
evaluability and outcomes of later rule checks.

\subsection{Prefix Repair and Rule-Level\texorpdfstring{\\}{ }Diagnosis (RQ3)}
\label{sec:prefix-repair-diagnosis}

\paragraph{Minimal repair and replay.}
An early error can block a later rule check or change its input
state. We select one fixed submission per model--game pair across
100 games and five models. Each vector receives a separate
diagnostic source copy. GPT-6 Astra repairs the first upstream
discrepancy that is causally unrelated to the tested rule.
After each edit, an independent replay executes the same setup
and action sequence. Repair stops when the vector passes,
the intended rule fails (including in setup or the prefix),
or the budget is exhausted.
Human spot-checks assess repair admissibility.
Appendix~\ref{app:prefix-repair-diagnosis} details the protocol;
Table~\ref{tab:prefix-repair-human-audit} reports audit results.

\begin{table}[t]
  \centering
  \captionsetup{font=footnotesize,skip=4pt}
  \caption{\textbf{Target evaluability and rule conformance by category.}
  Results cover 100 games and five models, with one fixed submission
  per model--game pair. All rates are percentages.}
  \label{tab:rf7-target-diagnosis}
  \footnotesize
  \setlength{\tabcolsep}{2pt}
  \begin{tabular*}{\columnwidth}{@{\extracolsep{\fill}}l r r r w{r}{2.75em} r@{}}
    \toprule
    & \multicolumn{3}{c}{\textbf{\shortstack{Original\\code}}}
      & \multicolumn{2}{c@{}}{\textbf{\shortstack{After\\minimal repair}}} \\
    \cmidrule(lr){2-4}\cmidrule(l){5-6}
    \textbf{Rule category} & \textbf{RF}
      & \textbf{ETR} & \textbf{CTA}
      & \textbf{ETR} & \textbf{CTA} \\
    \midrule
    Action legality & 26.1 & 21.7 & 99.6 & 49.7 & 87.2 \\
    Rule-constraint rejection & 30.3 & 27.8 & 99.9 & 61.6 & 89.6 \\
    Numerical/phase boundaries & 23.1 & 17.3 & 98.9 & 53.0 & 81.1 \\
    Explicit exceptions & 41.3 & 42.5 & 100.0 & 94.9 & 88.0 \\
    Hidden information & 31.4 & 38.4 & 99.7 & 61.8 & 79.2 \\
    Scoring & 19.3 & 17.3 & 97.7 & 73.9 & 85.7 \\
    Termination & 16.5 & 18.4 & 99.7 & 57.2 & 72.1 \\
    \midrule
    All categories & \repairRFBefore & \repairETRBefore
      & \repairCTABefore & \repairETRAfter & \repairCTAAfter \\
    \bottomrule
  \end{tabular*}
\end{table}

\paragraph{Upstream repair improves trace-level fidelity.}
Figure~\ref{fig:failure-types}(b) compares the selected submissions
with their diagnostic copies. Mean RF rises from \repairRFBefore\%
to \repairRFAfter\%, an increase of approximately
\repairRFChange{} percentage points. All five models improve by
33.0--37.6 points, with post-repair RF ranging from 51.1\% to 63.8\%.
The gains show that rule-targeted test failures extend beyond
the target operation to its supporting execution. Correct rule
execution therefore requires consistent interfaces and state
transitions. Appendix~\ref{app:prefix-failure-position} further shows that
post-repair prefix failures are concentrated later in execution
and closer to the target.

\paragraph{Target evaluability and rule conformance.}
Table~\ref{tab:rf7-target-diagnosis} separates target evaluability
from rule conformance. Evaluable Target Rate (ETR) measures the
fraction of all submission--vector records with a pass or
target-error verdict. Conditional Target Accuracy (CTA) measures
the pass rate within each stage's evaluable subset.
Both metrics pool records with equal weight, while RF uses frozen
vector weights and equal-game aggregation.

Original submissions combine \repairCTABefore\% CTA with only
\repairETRBefore\% ETR. Minimal upstream repair raises ETR to
\repairETRAfter\%, a gain of 33.7 percentage points.
Within the diagnostic programs' evaluable subset, CTA is
\repairCTAAfter\%, and 15.6\% of targets receive a target-error
verdict. These results identify two obstacles to reliable rule
implementation: obtaining a conclusive target evaluation and
satisfying the rule once evaluated. Upstream repair makes more
rule checks possible, but passing those checks remains a
separate challenge.

\paragraph{Termination remains error-prone within evaluable targets.}
\label{sec:rule-category-analysis}
Termination has the lowest post-repair category RF for every model
(38.7--56.8\%; Figure~\ref{fig:failure-types}(b)).
Its ETR of 57.2\% exceeds those of action legality and numerical
and phase boundaries, yet its CTA is the lowest at 72.1\%
(Table~\ref{tab:rf7-target-diagnosis}).
Thus, 27.9\% of evaluable termination targets receive an error
verdict: termination remains a rule-conformance bottleneck even
when a conclusive evaluation is available.
Scoring achieves higher ETR (73.9\%) and CTA (85.7\%).
Explicit exceptions provide a complementary contrast:
94.9\% of targets are evaluable, yet their CTA is 88.0\%.
High evaluability and correct rule behavior remain distinct
across these category-specific evaluations.

\begin{table}[!t]
  \centering
  \captionsetup{font=footnotesize,skip=4pt}
  \caption{\textbf{Game complexity and diagnostic performance.}
  Correlations of BGG weight with five-model mean RF before and after
  minimal repair over 100 games. Parentheses give \mbox{two-sided $p$-values.}}
  \label{tab:weight-score-correlation}
  \footnotesize
  \setlength{\tabcolsep}{3pt}
  \renewcommand{\arraystretch}{1.08}
  \begin{tabularx}{\columnwidth}{@{}l *{2}{>{\centering\arraybackslash}X}@{}}
    \toprule
    \textbf{Measure} & \textbf{Before repair} & \textbf{After repair} \\
    \midrule
    Pearson $r$ & $-0.417\;(1.62\times10^{-5})$ & $-0.225\;(0.0247)$ \\
    Spearman $\rho$ & $-0.497\;(1.45\times10^{-7})$ & $-0.219\;(0.0286)$ \\
    \bottomrule
  \end{tabularx}
\end{table}

\paragraph{The complexity--performance association weakens after repair.}
Across the same 100 games, the negative association between BGG
weight and five-model mean RF is smaller in magnitude after
minimal repair (Table~\ref{tab:weight-score-correlation}).
Pearson $r$ changes from $-0.417$ to $-0.225$, and Spearman
$\rho$ from $-0.497$ to $-0.219$.
This attenuation is consistent with upstream execution
contributing to the original complexity--performance association.
Higher BGG weight nevertheless remains associated with lower
diagnostic RF after repair.

\FloatBarrier
\section{Conclusion}
\label{sec:conclusion}

\bench brings a core software engineering challenge into coding-agent
evaluation: translating dense specifications into complete systems
that preserve interacting rules across long executions. Its 100
board-game implementation tasks combine frozen specification packages,
validated reference engines, and replayable tests constructed by
\test to support deterministic evaluation of system-level behavior.

Across five models, even the strongest achieves a Full-Suite Pass
Rate of only 16.0\%. Our diagnosis identifies difficulties in both
the execution needed to exercise a rule and the rule behavior itself.
Minimal upstream repair makes more targets evaluable, while rule
errors remain in the diagnostic programs, particularly for termination.
These findings emphasize that implementing individual rules is only
part of system construction: interfaces, state transitions, and rule
interactions must work together throughout execution.
\bench provides a reproducible testbed for studying this gap between
code generation and reliable system construction, with progress
measured by how faithfully delivered software realizes its
specification.

\clearpage
\appendix
\setcounter{topnumber}{4}
\setcounter{dbltopnumber}{4}
\renewcommand{\topfraction}{0.85}
\renewcommand{\dbltopfraction}{0.85}
\renewcommand{\textfraction}{0.15}
\renewcommand{\floatpagefraction}{0.75}
\renewcommand{\dblfloatpagefraction}{0.75}
\raggedbottom
\makeatletter
\setlength{\@fptop}{0pt}
\setlength{\@fpsep}{12pt plus 2pt minus 2pt}
\setlength{\@fpbot}{0pt plus 1fil}
\setlength{\@dblfptop}{0pt}
\setlength{\@dblfpsep}{12pt plus 2pt minus 2pt}
\setlength{\@dblfpbot}{0pt plus 1fil}
\makeatother

\enableappendixcontents
\section*{Appendix Contents}
\appendixcontents
\section{Benchmark Composition and Coverage}
\label{app:benchmark-composition}

\begin{figure*}[t]
  \centering
  \includegraphics[width=\textwidth]{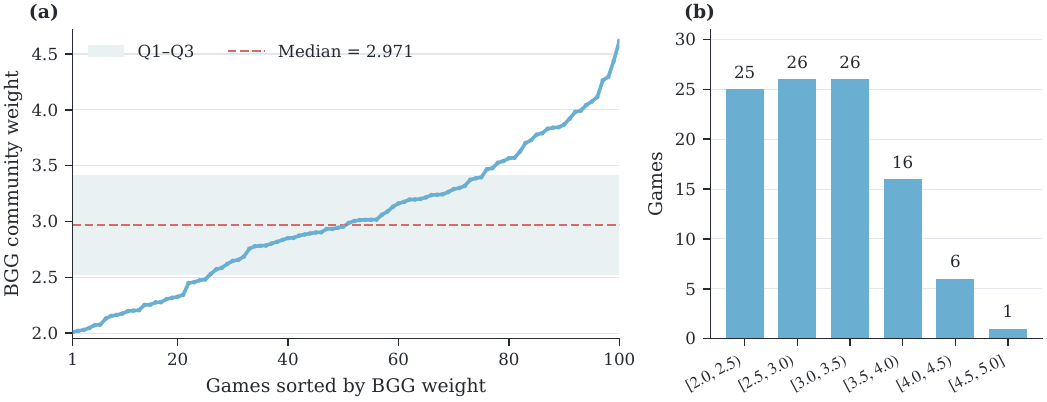}
  \caption{Complexity profile of the 100-game \BG benchmark.
  (a) Games sorted by BGG weight; the dashed line marks the median and
  shading marks the interquartile range. (b) Counts in half-point intervals.}
  \label{fig:benchmark-complexity-profile}
\end{figure*}

\begin{figure*}[t]
  \centering
  \includegraphics[width=\textwidth]{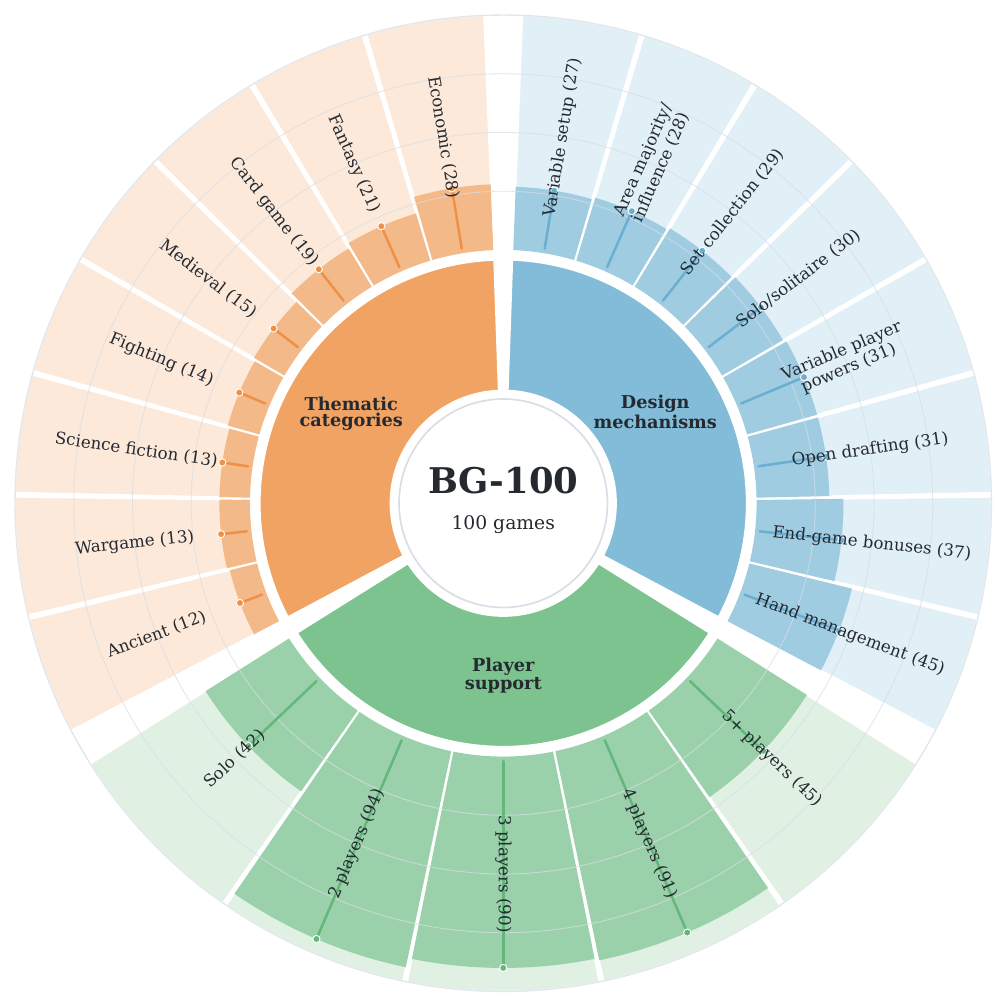}
  \caption{Multi-label composition of the 100-game \BG benchmark.
  Sectors show the eight most frequent mechanism tags, eight thematic
  categories, and five player-support labels. Radii and parenthesized values give game
  counts on a shared 0--100 scale; games can carry multiple labels.
  \textit{Solo/solitaire} names a BGG mechanism; \textit{Solo} denotes
  support for one player.}
  \label{fig:benchmark-coverage-profile}
\end{figure*}

All 100 games have a BoardGameGeek (BGG) weight above 2.0.
This rating summarizes players' assessments of rule and strategic
complexity. We examine its relationship with Rule Fidelity in
Table~\ref{tab:weight-score-correlation}.
Figures~\ref{fig:benchmark-complexity-profile}
and~\ref{fig:benchmark-coverage-profile} show the distribution of
ratings and the range of game mechanisms, themes, and player counts.

\paragraph{Complexity gradient.}
The benchmark spans BGG weights from 2.010 to 4.618.  Its median is 2.971, and
the middle 50\% lies between 2.517 and 3.414. The collection includes
49 games with a weight of at least 3.0 and 23 with a weight of at least 3.5.

\paragraph{Design and interaction coverage.}
The games span 138 BGG mechanism tags and 57 thematic categories.
The median number of mechanism tags per game is nine. Hand management
is the most common mechanism (45 games), and 33 mechanisms occur in
one game each. Of the 100 games, 42 support solo play, 94 support two
players, 90 support three, 91 support four, and 45 support five or more.
BGG tags identify five cooperative games, six team-based games, and
three games with scenarios or campaigns. Games can carry multiple tags
and support several player counts.

\subsection{Test-Vector Statistics and Prefix Lengths}
\label{app:test-vector-prefixes}

\test produces 9,624 test vectors across the 100 games in \BG, averaging
96.24 vectors per game. A vector's prefix length $\ell_v$ counts the public
actions preceding its target action. A length of zero places the target
immediately after initialization. Each vector contributes one observation;
distinct vectors sharing a prefix contribute separate observations.

The mean prefix length is 36.72 public actions with equal weight per vector
and 28.75 with equal weight per game. Prefix lengths range from 0 to 2,141
actions. Let $n_g=|\mathcal{V}_g|$ be the number of test vectors for game $g$.
The two means are
\begin{align}
  \bar{\ell}_{\mathrm{vector}}
    &= \frac{\sum_{g\in\mathcal{G}}\sum_{v\in\mathcal{V}_g}\ell_v}
             {\sum_{g\in\mathcal{G}}n_g},
       \label{eq:pooled-prefix-length}\\
  \bar{\ell}_{\mathrm{game}}
    &= \frac{1}{|\mathcal{G}|}
       \sum_{g\in\mathcal{G}}\frac{1}{n_g}
       \sum_{v\in\mathcal{V}_g}\ell_v.
       \label{eq:game-macro-prefix-length}
\end{align}

Table~\ref{tab:test-vector-prefixes} reports the prefix-length distribution.
For each interval, the vector-equal percentage is its share of all 9,624
vectors, and the game-equal percentage averages its share within each of
the 100 games.

\begin{table}[ht]
  \centering
  \caption{\textbf{Test-vector prefix-length distribution.}
  Length counts public actions before the target. Percentages use equal
  weight per vector or per game.}
  \label{tab:test-vector-prefixes}
  \small
  \setlength{\tabcolsep}{4pt}
  \renewcommand{\arraystretch}{1.12}
  \begin{tabular}{@{}lrrr@{}}
    \toprule
    Length & Vectors & \shortstack{Vector-equal\\(\%)} & \shortstack{Game-equal\\(\%)} \\
    \midrule
    0 & 2,373 & 24.66 & 28.63 \\
    1--5 & 2,047 & 21.27 & 24.52 \\
    6--10 & 1,089 & 11.32 & 9.79 \\
    11--20 & 1,075 & 11.17 & 10.53 \\
    21--50 & 1,241 & 12.89 & 11.68 \\
    51--100 & 881 & 9.15 & 7.34 \\
    101--200 & 593 & 6.16 & 5.04 \\
    201--500 & 261 & 2.71 & 2.05 \\
    501--1000 & 43 & 0.45 & 0.32 \\
    $\geq 1{,}001$ & 21 & 0.22 & 0.11 \\
    \midrule
    Total & 9,624 & 100.00 & 100.00 \\
    \bottomrule
  \end{tabular}
\end{table}

\section{Case Study of \test}
\label{app:bg-diver-case-study}

\paragraph{A rule interaction in War Chest.}
This case follows a retained vector that tests whether immediate victory
interrupts an unfinished multi-unit tactic. In the two-player game, placing
the sixth control marker ends the game immediately. The Footman tactic
normally gives each deployed Footman one maneuver, but a winning Control
action cancels the remaining maneuvers. This interaction requires a reachable
position with two deployed Footmen and a winning location available to the
first one.

\paragraph{From source rule to obligation.}
The obligation combines the control-marker victory condition in
\texttt{RULES.md} with the Footman and subordinate-choice rules in
\texttt{PLAYER\_API.md}.
\textsc{When}: the acting player has five control markers on the board,
two Footmen await maneuvers within an activated tactic, and the first
occupies a location not controlled by that player.
\textsc{Act}: the first Footman takes Control of its occupied location.
\textsc{Expect}: the sixth marker is placed, the acting player wins,
and the pending tactic ends without a maneuver by the second Footman.

\paragraph{Reaching the precondition.}
The saved exploration run instructed the LLM to activate the Footman tactic
and win with its first Control before maneuvering the second Footman.
The LLM selected actions from a shortlist of advertised legal choices;
the runtime executed them from a standard two-player setup.
The retained vector contains 104 public prefix actions from the saved LLM
trace. The last prefix action activates the tactic. The resulting
observation shows player~1 with five control markers and two pending Footmen at
\texttt{hex-r04-xm2} and \texttt{hex-r08-x0}.
The target is the next recorded decision:
\begin{quote}
\small\ttfamily
type=Control, actor=1,\\
source=hex-r04-xm2
\end{quote}
We record the random draws so that replay starts from the standard
setup and reaches the same position.

\paragraph{Observed transition.}
The target is advertised as legal and is accepted. Control of
\texttt{hex-r04-xm2} changes from player~0 to player~1: player~1's marker
count rises from five to six, while player~0's falls from five to four.
The engine returns \texttt{is\_terminal=true},
\texttt{winners=[1]}, an empty legal-action list, and no pending choice.
The second Footman remains at \texttt{hex-r08-x0}.

\paragraph{Checking meaning and reproducibility.}
Separate audit code recomputes marker counts from board ownership, checks
the six-marker terminal threshold and winner, and requires no legal actions
after victory. A second auditor derives legal-action sets from public
observations, board topology, unit data, and interface rules. Both audits
pass using rule checks implemented independently of the reference engine.
Replay certification confirms that a fresh reference instance reproduces
all 104 prefix checkpoints and the saved target
pre-state, acceptance, and post-state.

\section{Prompt Template of \test}
\label{app:bg-diver-prompts}
\providecommand{\BGPromptField}[1]{\texttt{\textless{}\textless#1\textgreater{}\textgreater}}
\providecommand{\BGPromptHeading}[1]{\par\smallskip\begingroup\interlinepenalty=10000\hyphenpenalty=10000\noindent\textbf{#1}\par\endgroup\nobreak\smallskip}

At each decision, the \test explorer selects a numbered action
(Section~\ref{sec:bg-diver}). The runtime fills in the fields marked
by double angle brackets. The coverage frontier lists rules that
remain to be tested. Each entry gives the precondition (\textsc{When})
and trigger (\textsc{Act}). A separate checker tests the expected
outcome (\textsc{Expect}).

The War Chest run in Appendix~\ref{app:bg-diver-case-study} uses
the same numbered choices with a game-specific strategy objective
in the system prompt and a compact public view in the user prompt.

\subsection{Explorer System Prompt}
\label{app:bg-diver-system-prompt}

This prompt defines action selection as the explorer's task and specifies
its JSON reply format.

\begin{promptbox}[Prompt for \test Explorer: System]{promptexplorer}{prompt:bg-diver-system}
You are exploring a board game engine to find situations that test its rules.

You are not judging the engine and you will never be told whether it behaved
correctly. Your only job is to choose the next action so that as many rules
as possible get exercised.

Answer with one JSON object and nothing else:

{\raggedright\ttfamily\hangindent=1em\hangafter=1
\{"choice": <integer id from the OPTIONS list>,\newline
"target": "<obligation id or empty>",\newline
"why": "<one short sentence>"\}\par}
\end{promptbox}

\subsection{Per-Decision Prompt}
\label{app:bg-diver-decision-prompt}

This prompt presents the current situation, the coverage frontier, the
recent trajectory, and the numbered options. By default, the state is
truncated to 6,000 characters. The frontier lists at most five unvalidated
obligations, ranked to favor critical, rarely reached, and currently
reachable ones. The options comprise at most eight boundary candidates
followed by at most 40 advertised legal actions. A supplied game-specific
digest populates the mechanics block. Frontier entries retain populated
fields, and \BGPromptField{OUTCOME} is \emph{accepted} or
\emph{refused}.

\begin{promptbox}[Prompt for \test Explorer: Decision]{promptexplorer}{prompt:bg-diver-decision}
\raggedright
GAME: \BGPromptField{CASE}\quad game \BGPromptField{GAME\_ID}, turn
\BGPromptField{TURN}\\
YOU ARE PLAYING AS SEAT \BGPromptField{ACTOR} of
\BGPromptField{NUM\_PLAYERS}.

\BGPromptHeading{GAME MECHANICS FOR REACHABILITY PLANNING:}
\BGPromptField{GAME\_CONTEXT}

\BGPromptHeading{STATE:}
\BGPromptField{STATE\_JSON}

\smallskip
Coverage frontier (\BGPromptField{N\_UNVALIDATED} obligation(s) still
unvalidated; \BGPromptField{N\_SHOWN} shown, most useful first):
\begin{itemize}[leftmargin=1em,label={-},nosep]
\item \BGPromptField{OBLIGATION\_ID} (\BGPromptField{CATEGORY},
  \BGPromptField{CRITICALITY})\\
  situation wanted: \BGPromptField{SITUATION}\\
  how to get there: \BGPromptField{REACH\_HINT}\\
  exact reach constraints (authoritative if the prose hint conflicts):
  \texttt{\{"precondition":}\allowbreak\BGPromptField{PRECONDITION}\texttt{,}\allowbreak
  \texttt{"trigger":}\allowbreak\BGPromptField{TRIGGER}\texttt{\}}\\
  reachable now with: \BGPromptField{SUGGESTED\_ACTIONS}\\
  boundary candidate available now
\item \ldots
\end{itemize}

\BGPromptHeading{RECENT ACTIONS:}
\begin{itemize}[leftmargin=1em,label={},nosep]
\item turn \BGPromptField{T}: player \BGPromptField{PLAYER}
  \BGPromptField{ACTION} (\BGPromptField{OUTCOME})
\item \ldots
\end{itemize}

\BGPromptHeading{OPTIONS:}
\begin{itemize}[leftmargin=1em,label={},nosep]
\item \BGPromptField{I}: \BGPromptField{PROBE\_ACTION}\quad
  \texttt{<-} boundary candidate for reaching \BGPromptField{OBLIGATION\_ID}
\item \BGPromptField{J}: \BGPromptField{LEGAL\_ACTION}
\item \ldots
\item (+\BGPromptField{N\_HIDDEN} further advertised action(s) not shown;
  pick from the ids above)
\end{itemize}

\smallskip
Reply with the JSON object only.
\end{promptbox}

\subsection{Format-Repair Prompt}
\label{app:bg-diver-repair-prompt}

If a reply does not select a listed option, the explorer appends the
truncated reply and this message to the conversation and retries a bounded
number of times.

\begin{promptbox}[Prompt for \test Explorer: Format Repair]{promptexplorer}{prompt:bg-diver-repair}
That was not usable. Reply with exactly one JSON object of the form
\texttt{\{"choice": <id>, "target": "", "why": ""\}} where \texttt{<id>} is
one of the ids in OPTIONS.
\end{promptbox}

\section{Experiment Details}
\label{app:experiment-details}

\subsection{Model Configurations}
\label{app:model-configurations}

Table~\ref{tab:model-configurations} lists the configuration for the
five models in the main comparison:
DeepSeek-V4.1-Flash, Qwen3.8-Flash, GLM-5.3-Flash, GPT-6.1 Sol,
and Claude-Opus-5.5.

\begin{table*}[t]
  \centering
\caption{\textbf{Model configurations and specifications.}
Settings and token limits. -- indicates a parameter that cannot be
explicitly configured through the API; K and M denote thousands
and millions of tokens.}
  \label{tab:model-configurations}
  \scriptsize
  \setlength{\tabcolsep}{3pt}
  \renewcommand{\arraystretch}{1.2}
  \begin{tabularx}{\textwidth}{@{}l *{6}{>{\centering\arraybackslash}X}@{}}
    \toprule
    \textbf{Model}
      & \textbf{Temperature}
      & \textbf{Top-$p$}
      & \textbf{Top-$k$}
      & \shortstack{\textbf{Max output}\\\textbf{tokens}}
      & \shortstack{\textbf{Max}\\\textbf{context}}
      & \shortstack{\textbf{Thinking}\\\textbf{strength}} \\
    \midrule
    Claude-Opus-5.5    & -- & -- & -- & 128K & 1M & high \\
    DeepSeek-V4.1-Flash & -- & 1.0 & -- & 384K & 1M & high \\
    GLM-5.3-Flash      & 1.0 & 0.95 & -- & 128K & 1M & high \\
    GPT-6.1 Sol        & -- & -- & -- & 128K & 1M & high \\
    Qwen3.8-Flash       & 1.0 & 0.95 & 20 & 128K & 991K & xhigh \\
    \bottomrule
  \end{tabularx}
\end{table*}

\subsection{Agent Harnesses and Repeated Trials}
\label{app:harness-trials}

Claude Code is the primary harness. Supplementary comparisons use
Codex and XWatt. Agents receive the game documents, resources, and executable scaffold
in a development workspace. Private references and evaluation artifacts are
held by the evaluator. The same instruction format specifies the game,
engine directory, and importable package for each task.

Table~\ref{tab:main-results} summarizes five independent evaluation rounds
per model, each covering 100 games. Each final submission is scored against
its frozen suite. Run records bind the submission to its game package,
harness, model settings, resource limits, and stopping rule.

\paragraph{Development budget.}
Each run ended when the agent finished or reached 300 successful
model calls. We then evaluated the final submission offline.

\subsection{Reported Scores and Aggregation}
\label{app:empirical-scores}

The main results use frozen vector weights for RF and
unweighted vector pass rates for the seven rule categories. Let
$z_{m,g,r,v}\in\{0,1\}$ indicate whether model $m$'s submission for game $g$
in round $r$ passes vector $v$, and let $w_{g,v}$ be that vector's frozen
weight. The game's RF is
\begin{equation}
 \mathrm{RF}^{(r)}_g(m)=100\,
 \frac{\sum_{v\in\mathcal{V}_g}w_{g,v}z_{m,g,r,v}}
      {\sum_{v\in\mathcal{V}_g}w_{g,v}}.
 \label{eq:empirical-weighted-score}
\end{equation}
For the vectors $\mathcal{V}_{g,c}$ assigned to category $c$, the category
pass rate is
\begin{equation}
 C_{m,g,r,c}=100\,
 \frac{\sum_{v\in\mathcal{V}_{g,c}}z_{m,g,r,v}}
      {|\mathcal{V}_{g,c}|}.
 \label{eq:empirical-category-pass-rate}
\end{equation}
Each round averages RF equally over the 100 games and category
rates equally over games containing that category. The full-suite pass rate
is the percentage of games passing every vector. Table~\ref{tab:main-results}
reports the mean and population standard deviation across the five round
summaries. Standard deviations for all rates are in percentage points.
Appendix~\ref{app:category-scores} summarizes category aggregation.

\subsubsection{Sensitivity of Rule Fidelity to Scoring Weights}
\label{app:weight-sensitivity}

Each scoring obligation carries equal weight within a game.
For an obligation with $n$ scoring vectors, each vector receives
$1/n$ of the obligation's weight. Auxiliary checks receive zero
weight. We recomputed RF for the 500 original submissions in
Section~\ref{sec:prefix-repair-diagnosis}, holding the test
verdicts fixed and averaging equally across games.

\begin{table*}[t]
  \centering
  \caption{\textbf{Sensitivity of RF to scoring weights.}
  Each comparison uses one original submission per model and game.
  Experts assigned category weights for 20 games.}
  \label{tab:weight-sensitivity}
  \small
  \renewcommand{\arraystretch}{1.12}
  \begin{tabular*}{\textwidth}{@{\extracolsep{\fill}}lrrrrr@{}}
    \toprule
    & \multicolumn{3}{c}{100 games} & \multicolumn{2}{c}{20 games} \\
    \cmidrule(lr){2-4}\cmidrule(l){5-6}
    Model & Original & Equal categories & Equal prefixes & Original & Expert weights \\
    \midrule
    Claude-Opus-5.5     & 24.95 & 24.05 & 23.43 & 16.93 & 15.53 \\
    DeepSeek-V4.1-Flash & 25.75 & 25.28 & 25.01 & 18.96 & 19.21 \\
    GLM-5.3-Flash       & 21.50 & 21.30 & 20.45 &  7.09 &  6.56 \\
    GPT-6.1 Sol         & 30.82 & 30.46 & 29.19 & 28.09 & 27.63 \\
    Qwen3.8-Flash       & 16.29 & 15.47 & 15.25 &  6.42 &  5.91 \\
    \bottomrule
  \end{tabular*}
\end{table*}

We assigned equal weight to each rule category in a game or
to each distinct action prefix. When $k$ tests shared a prefix,
each received $1/k$ of its weight.

Three experts independently weighted the categories for 20 games
(Kendall's $W=0.979$). They ranked the same category first in
18 games. Expert weights shifted RF by $-1.40$ to $+0.25$ points.
Each alternative preserved the model ranking on the same games
(Spearman's $\rho=1.00$ and Kendall's $\tau=1.00$,
Table~\ref{tab:weight-sensitivity}).

\subsection{Agent Resource Usage}
\label{app:resource-usage}

Table~\ref{tab:resource-usage} summarizes per-game resource use under
Claude Code, with average interaction lengths ranging from 86.2 to
227.8 turns across models.
GLM-5.3-Flash consumes the most input tokens (36.78M), whereas GPT-6.1 Sol
has the highest reported monetary cost (\$23.881 per game).

\begin{table}[!b]
  \centering
  \caption{\textbf{Per-game resource usage with Claude Code.}
  Means of turns, cumulative input and output tokens, and cost in USD.
  M denotes one million tokens; output includes recorded reasoning tokens.}
  \label{tab:resource-usage}
  \scriptsize
  \setlength{\tabcolsep}{1pt}
  \renewcommand{\arraystretch}{1.12}
  \begin{tabularx}{\columnwidth}{@{}l *{4}{>{\centering\arraybackslash}X}@{}}
    \toprule
    \textbf{Model}
      & \shortstack{\textbf{Avg.}\\\textbf{Turns}}
      & \shortstack{\textbf{Input}\\\textbf{Tokens}}
      & \shortstack{\textbf{Output}\\\textbf{Tokens}}
      & \textbf{Cost} \\
    \midrule
    \tablemodellogo{claude_model.png}{Claude-Opus-5.5}
      & 106.6 & 10.10M & 0.474M & 18.413 \\
    \rowcolor{TableStripe}
    \tablemodellogo{deepseek.png}{DeepSeek-V4.1-Flash}
      & 101.7 & 16.42M & 0.151M & 0.221 \\
    \tablemodellogo{zhipu.png}{GLM-5.3-Flash}
      & 227.8 & 36.78M & 0.184M & 4.278 \\
    \rowcolor{TableStripe}
    \tablemodellogo{gpt.png}{GPT-6.1 Sol}
      & 174.6 & 12.95M & 0.133M & 23.881 \\
    \tablemodellogo{qwen.png}{Qwen3.8-Flash}
      & 86.2 & 17.72M & 0.200M & 0.379 \\
    \bottomrule
  \end{tabularx}
\end{table}

\subsection{Agent Prompt}
\label{app:agent-prompt}

All models receive a minimal task instruction naming the game, engine
directory, and importable Python package. For example, the Concordia task
uses the following prompt:
\begin{quote}
\small
Implement the Concordia game engine in \texttt{starter/src/concordia/}
using the materials available in the workspace. Keep the package
importable as \texttt{concordia}.
\end{quote}

\subsection{Harness Ablation}
\label{app:harness-ablation}

Table~\ref{tab:harness-ablation} reports results for
Codex~\citep{openai2025codex} and XWatt.

XWatt is our in-house multi-agent system (MAS) for software engineering.
A main agent interprets the task, organizes the development process, and
delegates subtasks to sub-agents as needed. Sub-agents can analyze
documents, implement components, and validate or repair code. Each agent
maintains its own context and exchanges progress and results through
messages, enabling the main agent to coordinate concurrent work and
integrate the outputs into the implementation. We evaluate XWatt with
GLM-5.3-Flash on all 100 games, using a shared budget of 300 model calls
per agent team and an instruction requiring at least one sub-agent
dispatch.

\providecommand{\best}{\cellcolor[HTML]{B8E7E1}}
\providecommand{\second}{\cellcolor[HTML]{D4FAFC}}
\providecommand{\tablemodellogo}[2]{%
  \raisebox{-0.16em}{%
    \includegraphics[height=1.05em,keepaspectratio]{figures/logos/#1}%
  }%
  \hspace{0.28em}{\fontsize{7}{8}\selectfont #2}%
}
\providecommand{\rfcategoryheader}[1]{%
  \parbox[c][26pt][c]{\linewidth}{%
    \centering\fontsize{7}{8}\selectfont\bfseries #1%
  }%
}
\definecolor{TableStripe}{HTML}{F1F4F7}

\begin{table*}[t]
  \centering
  \scriptsize
  \setlength{\tabcolsep}{0.5pt}
  \renewcommand{\arraystretch}{1.12}
  \caption{Results with the Codex and XWatt harnesses. Scores are percentages.}
  \label{tab:harness-ablation}

  \begin{tabularx}{\textwidth}{@{}l *{8}{>{\centering\arraybackslash}X}@{}}
    \toprule
    \textbf{Model}
      & \rfcategoryheader{Action\\Legality}
      & \rfcategoryheader{Rule-Constraint\\Rejection}
      & \rfcategoryheader{Num./Phase\\Bounds.}
      & \rfcategoryheader{Explicit\\Except.}
      & \rfcategoryheader{Hidden\\Info.}
      & \rfcategoryheader{Scoring}
      & \rfcategoryheader{Termination}
      & \rfcategoryheader{Overall} \\
    \midrule
    \multicolumn{9}{l}{\textit{Harness: Codex}} \\
    \midrule
    \tablemodellogo{claude_model.png}{Claude-Opus-5.5}
      & 17.4 & 19.9& 14.5  & 50.0 & 24.6  & 16.8 & 11.1 & 15.0  \\
    \rowcolor{TableStripe}
    \tablemodellogo{deepseek.png}{DeepSeek-V4.1-Flash}
      & 29.3  & 37.3  & 27.2  & 44.7 & 36.5 & 18.2  & 21.3& 28.4 \\
    \tablemodellogo{zhipu.png}{GLM-5.3-Flash}

      & 24.6  & 29.6& 21.6 & 18.9 & 30.3  & 16.8 & 17.9  & 23.0 \\
    \rowcolor{TableStripe}
    \tablemodellogo{gpt.png}{GPT-6.1 Sol}
      & 29.0  & 35.1  & 28.8& 62.5  & 42.9& 25.1& 23.7 & 27.6  \\
    \tablemodellogo{qwen.png}{Qwen3.8-Flash}
      & 24.1  & 27.6 & 20.9  & 36.2  & 27.3  & 19.4 & 13.4& 21.8 \\
    \midrule
    \multicolumn{9}{l}{\textit{Harness: XWatt}} \\
    \midrule
    \tablemodellogo{zhipu.png}{GLM-5.3-Flash}
      & 26.2 & 31.3 & 22.2 & 41.3 & 33.7 & 22.0 & 15.8 & 23.7 \\
    \bottomrule
  \end{tabularx}
\end{table*}

Across the 100 first-round XWatt runs, the submitted engines contain
an average of 2,392.87 lines of Python, including retained starter code
(Appendix~\ref{app:engine-source-size}). XWatt receives 223.95 model responses
per run. Recorded cumulative input and output token counts average 25.034M and
477.31K per run, respectively. The main agent's final prompt
length averages 118.32K tokens.

XWatt creates 217 sub-agents across these runs, averaging 2.17 per run.
Of these, 95 are assigned to implementation or data handling,
57 to testing or validation, 63 to rule analysis or review, and
2 to other roles.
The 100 runs record 222 context compactions (2.22 per run), comprising
106 in main agent sessions and 116 in sub-agent sessions. Sub-agents
account for 52.3\% of these compactions.

\paragraph{Claude Code and Codex.}
On Codex, each of the five models completed five rounds of
100 games, yielding 2,500 submissions.
GPT-6.1 Sol scored
$31.45\pm0.53$ RF with Claude Code and $27.59\pm1.30$ with
Codex. Its Full-Suite Pass Rates were $16.0\pm0.6\%$ and
$15.4\pm1.0\%$, respectively. These values give the mean
and standard deviation across five rounds. GPT-6.1 Sol had
the highest Full-Suite Pass Rate on both harnesses.

\begin{table}[t]
  \centering
  \caption{\textbf{Full-Suite Pass Rates} over five rounds.}
  \label{tab:harness-full-suite}
  \small
  \begin{tabular*}{\columnwidth}{@{\extracolsep{\fill}}lrr@{}}
    \toprule
    Model & Claude Code & Codex \\
    \midrule
    Claude-Opus-5.5     &  7.2\% &  6.8\% \\
    DeepSeek-V4.1-Flash & 10.4\% &  9.6\% \\
    GLM-5.3-Flash       &  8.2\% &  7.8\% \\
    GPT-6.1 Sol         & 16.0\% & 15.4\% \\
    Qwen3.8-Flash       &  7.4\% &  6.6\% \\
    \bottomrule
  \end{tabular*}
\end{table}

\paragraph{Model rankings across harnesses.}
Across harnesses, Spearman's rank correlation was 0.90 for Full-Suite
Pass Rate (Table~\ref{tab:harness-full-suite}) and 0.60 for RF
(Tables~\ref{tab:main-results} and~\ref{tab:harness-ablation}).
Claude-Opus-5.5 ranked third in RF with
Claude Code (25.2) and fifth with Codex (15.0).

GPT-6.1 Sol and DeepSeek-V4.1-Flash exchanged first and second
place in RF. On Codex they scored 27.6 and 28.4, respectively.
The 95\% confidence interval for the difference on Codex
(GPT minus DeepSeek) was $[-6.74,5.08]$ points. Both models
scored above GLM-5.3-Flash and Qwen3.8-Flash on both harnesses.

\subsection{Evaluation Protocol and Validity Audits}
\label{app:evaluation-validity}

\subsubsection{Frozen Evaluation Artifacts}
\label{app:evaluation-artifacts}

The obligation registry is fixed independently of test generation.
Each entry links a source rule to its \textsc{When}, \textsc{Act},
and \textsc{Expect}, primary category, and coverage status.
The scoring manifest requires at least one qualified targeted vector
per scoring obligation.

Each vector specifies its setup, actors, randomness controls, action
sequence, and checker. Targeted vectors also identify their obligation
and target. The specification, reference engine, scoring manifest, checkers,
and replay settings are frozen before candidate evaluation.
Qualification evidence links each vector to these artifacts.

\paragraph{Reference engines and specification sufficiency.}
Experts developed the reference engines with GPT-6 Astra, documented
each convention in the public specifications, and checked each engine
manually. All 100 engines passed their entire frozen test suites.

In a blinded audit, three external experts assessed 200 obligations
from 20 games sampled across BoardGameGeek weight quartiles.
The public specifications alone fully determined the required
behavior for 194 obligations (97.0\%). Six had minor ambiguities
at rule boundaries, and none lacked required information.
Agreement was 98.33\% (Gwet's $\mathrm{AC1}=0.983$).

\subsubsection{Category Pass Rates}
\label{app:category-scores}

Let $\mathcal{V}_{g,c}$ contain the vectors assigned to category $c$ in
game $g$, and let $\mathcal{G}_c$ contain games with at least one such
vector. Using the binary verdicts $b_{m,g,v}$ from
Section~\ref{sec:evaluation-methodology}, the category pass rate is
\begin{equation}
  C_c(m)
    = \frac{100}{|\mathcal{G}_c|}
      \sum_{g\in\mathcal{G}_c}
      \frac{\sum_{v\in\mathcal{V}_{g,c}}b_{m,g,v}}
           {|\mathcal{V}_{g,c}|}.
  \label{eq:category-rule-fidelity}
\end{equation}
Vectors within each category and games in the averaging set receive
equal weight. 

\subsubsection{Rule-Obligation Coverage}
\label{app:obligation-coverage}

For each rule obligation, we check whether a test reached the required
state, performed the target action, and verified the expected result
(Equation~\ref{eq:obligation-coverage}). The audit records covered and
total obligations by game and category, the mean coverage across games,
and the reasons individual obligations remained uncovered.

\paragraph{Exploration under matched budgets.}
The \test explorer uses GLM-5.3-Flash. We repeated the
comparison in Section~\ref{sec:coverage-validity} with five
random seeds (42, 102, 202, 302, and 402). For each seed, both
methods used the same reference engines, initial setups,
sequences of random events, and checkers. At a given state,
both chose from the same pool of up to 40 legal actions and
eight boundary or invalid-action probes. \test chose actions
to reach uncovered obligations. Untargeted exploration sampled
uniformly from the same pool. Each legal move or rejected probe
consumed one step of the 10,000-step budget per game, with a limit
of 2,500 steps per episode.

Across seeds, \test certified an average of 8,362 of 9,480
obligations ($88.21\pm0.19\%$), compared with 4,699
($49.57\pm0.38\%$) for untargeted exploration. The mean gain was
38.64 percentage points. The largest gains were in termination
(50.05 points), explicit exceptions (49.53), and scoring (47.19).
Coverage also increased for numerical and phase boundaries
(40.30), rule-constraint rejection (39.40), hidden information
(33.61), and action legality (27.50).

\subsubsection{Independent Audit of Automated Passes}
\label{app:pass-audit}

We used a prespecified stratified sample spanning games and all
seven rule categories. For each trace,
two board-game experts independently checked the observed behavior
against the public specifications, interface requirements, and target
rule. They were blind to the model, automated verdict, and reference
code. Disagreements went to independent review or arbitration.
The audit records each decision and its adjudication status.

Let $N_{\mathrm{wrong}}$ count automated Passes adjudicated as incorrect and
$N_{\mathrm{adjudicated}}$ count audited Passes with final adjudication:
\begin{equation}
  \mathrm{FalsePassRate}
    = \frac{N_{\mathrm{wrong}}}{N_{\mathrm{adjudicated}}}.
  \label{eq:false-pass-rate}
\end{equation}
For strata with unequal sampling probabilities, we weight each
observation by the inverse of its selection probability.

\paragraph{False-pass audit results.}
We sampled 350 automated \textsc{Pass} verdicts, with 50 per category
and 70 per model, and added 70 \textsc{Fail} controls. The experts
agreed on 415 of 420 traces (98.81\%, Cohen's $\kappa=0.96$).
The audit identified 69 of the 70 controls as failures.

The experts found four false passes, one each in action legality,
numerical and phase boundaries, explicit exceptions, and scoring
(Table~\ref{tab:validity-audits}). In the worst case, these four
errors changed each model's RF by less than 0.4 points and left the
ranking unchanged.

\begin{table}[t]
  \centering
  \caption{\textbf{False passes and detected defects.}
  Rates and 95\% confidence limits are percentages.}
  \label{tab:validity-audits}
  \small
  \setlength{\tabcolsep}{3pt}
  \begin{tabular}{@{}lrrr@{}}
    \toprule
    Outcome & Count & Rate & 95\% CI \\
    \midrule
    False passes & 4/350 & 1.14 & $[0.45, 2.90]$ \\
    Mutants detected & 534/600 & 89.00 & $[86.24, 91.26]$ \\
    Real defects detected & 109/120 & 90.83 & $[84.33, 94.80]$ \\
    \bottomrule
  \end{tabular}
\end{table}

\subsubsection{Rule-Defect Detection}
\label{app:defect-detection}

We selected defects after freezing the suite and recorded the protocol
and suite versions for each evaluation.

\paragraph{Semantic mutation.}
We injected defects into reference engines that passed the full suite.
The six operators changed thresholds by one, altered turn order,
changed exceptions or scoring, introduced side effects for invalid
actions, or exposed hidden information. We retained a modified engine
as a valid mutant if the code passed syntax checks, could be imported
and run, and changed the behavior of the rule. We recorded the checks
and validity decision for each mutant.
For valid mutants $\mathcal{M}$ and detected mutants
$\mathcal{K}\subseteq\mathcal{M}$,
\begin{equation}
  \mathrm{MutationScore}
    = \frac{|\mathcal{K}|}{|\mathcal{M}|}.
  \label{eq:semantic-mutation-score}
\end{equation}
A mutant counts as detected if the injected defect causes a
reproducible test failure. Each mutant counts once.

We applied the six mutation operators to all 100 reference engines.
The frozen suites detected 534 of 600 valid mutants (89.00\%,
Table~\ref{tab:validity-audits}). Detection rates ranged from
83\% to 94\% across operators.

\paragraph{Independent real defects.}
Independently of test development, we collected 120 pairs of faulty
and corrected implementations across the seven rule categories.
Experts verified that each defect violated a rule or interface
requirement. A defect counted as detected if it caused the faulty
version to fail and the corrected version passed. We counted each
distinct defect once.
The suites detected 109 of 120 defects (90.83\%,
Table~\ref{tab:validity-audits}).

\subsubsection{Blinded Playtesting and Rule Fidelity}
\label{app:playtesting}

We selected five games spanning tile drafting, card effects,
auctions, route movement, and cooperative play. For each game,
we chose three agent-built engines with low, intermediate, and
high Rule Fidelity (RF). Three players per game, each with at
least two hours of prior experience with that game, played all
three engines under blinded conditions. Each player spent
30 minutes per engine playing solo or against bots and rated
rule correctness on a scale from 0 to 4. Across the 15 engines,
the mean of the three ratings correlated with RF (Pearson's
$r=0.902$, Spearman's $\rho=0.919$).

\section{First-Observed Failure Classification}
\label{app:failure-classification}

\paragraph{Classification evidence.}
We analyze the recorded failures of five models, with one submission
selected uniformly per model--game pair before classification.
Each record binds the submission to its task,
frozen vectors, and scoring report. The classifier receives the first
observed discrepancy and relevant rule and code excerpts. Reference
expectations and candidate observations are identified separately. Task
and suite versions follow each selected run's bound evaluation artifacts.

\paragraph{Labels.}
DeepSeek Flash assigns the six error types in
Section~\ref{sec:execution-diagnosis} using one fixed prompt. When a check
satisfies multiple definitions, the precedence is \textsc{Contract} $>$
\textsc{Protocol} $>$ \textsc{Execution} $>$ \textsc{Legality} $>$
\textsc{Outcome} $>$ \textsc{State}. Invalid action schemas receive
\textsc{Contract}; semantic differences in valid action sets receive
\textsc{Legality}. Chance-replay violations receive \textsc{Protocol}.
An \textsc{Outcome} label requires a documented scoring or termination
condition. These automated labels describe the first failed check, with
uncertainty retained in the annotation record.

\paragraph{Aggregation.}
Figure~\ref{fig:failure-types}(a) pools classified failures across games
and normalizes counts within each model. Each classified failed vector
contributes once, so one implementation defect can contribute several
observations. 

\paragraph{Agreement on failure labels.}
GLM-5.3-Flash classified 37,540 failed vectors using the six error
types in Section~\ref{sec:execution-diagnosis}. Its labels agreed
with DeepSeek-V4.1-Flash on 94.30\% of cases
(Cohen's $\kappa=0.920$). In a blinded audit of 150 cases,
two human reviewers agreed on 92.67\% of labels
($\kappa=0.912$). DeepSeek agreed with the first reviewer
on 95.33\% ($\kappa=0.944$) and with the second on 96.00\%
($\kappa=0.952$).

\section{Interface Contract Audit}
\label{app:interface-contract-audit}

\paragraph{Audit procedure.}
Reviewers checked every failure labeled \textsc{Contract} against
the version of \texttt{PLAYER\_API.md} given to the agent. For each
case, they identified the documented requirement, checked how the
evaluator applied it, and compared the engine's response with the
allowed responses. For missing fields and differences in data format,
reviewers also checked which fields were optional and which alternative
representations the interface allowed. Every reviewed failure violated
a mandatory requirement.

\paragraph{Effect on callers.}
A caller relies on the interface to use a component independently of
its implementation~\citep{parnas1972criteria}. The contract specifies
what the caller must supply and what the component must
return~\citep{meyer1992applying}. If an engine returns a value under
the wrong key, a caller looking up the required key will miss it.

\paragraph{Pilot example.}
In a pilot run, a tool flagged \texttt{hands} in place of the required
\texttt{hand} field in a player's private observation. While renaming
the field, the agent noticed that the engine exposed every player's
cards and fixed the visibility error. In the main evaluation, agents
received the interface specification without this tool.

\section{Prefix Repair and Rule-Level Diagnosis}
\label{app:prefix-repair-diagnosis}

\paragraph{Repair and replay.}
We select one submission per model and game, giving 500 submissions
across five models and 100 games. For each test, we identify its
target rule and operation and make a fresh copy of the submitted code.
If an earlier failure blocks the test, GPT-6 Astra attempts to repair
the first discrepancy judged unrelated to the target rule.
Successive edits apply to the same copy within a test.

After each edit, an independent replay uses the original setup,
actors, random events, action sequence, and normalization rules.
Repair stops when the test passes, the repair budget runs out,
or the target rule fails at any point, including setup or the prefix.

At the target, the input state and relevant execution history must
match the reference. For an action, prescribed rejection, or query,
we compare acceptance or rejection, state changes, outputs, and
information visible to each player. Each record links the original
submission to its patches, replayed versions, observed discrepancies,
and final verdict. It also identifies edits to shared code or logic
that affects the target rule.

\paragraph{Human spot-checks.}
We sample tests that first yielded a verdict after repair, stratifying
by source model, rule category, and number of repairs. Two experts
independently review all patches and the prefix replay for each
submission--test pair. Table~\ref{tab:prefix-repair-human-audit}
reports their judgments, exact agreement, and Cohen's $\kappa$.

\begin{table}[t]
  \centering
  \small
  \caption{\textbf{Human spot-checks of minimal prefix repair.}
  Repair admissibility and human inter-annotator agreement for repairs
  performed by GPT-6 Astra.}
  \label{tab:prefix-repair-human-audit}
  \setlength{\tabcolsep}{4pt}
  \renewcommand{\arraystretch}{1.12}
  \begin{tabularx}{\columnwidth}{@{}>{\raggedright\arraybackslash}Xr@{}}
    \toprule
    Metric & Value \\
    \midrule
    Sample size & 300\\
    Human annotators & 2 \\
    Valid repairs, $n$ (\%) & 288(96.0) \\
    Invalid repairs, $n$ (\%) & 7(2.3) \\
    Inconclusive repairs, $n$ (\%) & 5(1.7) \\
    Exact agreement, $n$ (\%) & 298 (99.3) \\
    Cohen's $\kappa$ & 0.91\\
    \bottomrule
  \end{tabularx}
\end{table}

\paragraph{Diagnostic RF.}
Let $\mathcal{D}_g$ contain the frozen vectors for game $g$, with their
recorded nonnegative weights $w_{g,v}$. Let $p_{m,g,v}$ indicate that
the diagnostic program passes all checks in frozen vector $v$.
Diagnostic RF is
\begin{equation}
  \mathrm{RF}^{\mathrm{diag}}_g(m)=100\,
  \frac{\sum_{v\in\mathcal{D}_g} w_{g,v}p_{m,g,v}}
       {\sum_{v\in\mathcal{D}_g} w_{g,v}}.
  \label{eq:diagnostic-all-vector-pass-rate}
\end{equation}
Original RF uses the unedited submission for all tests. Diagnostic
RF combines the results from the separate copies.
Figure~\ref{fig:failure-types}(b) gives each game equal weight.
Within a category, we normalize the test weights for each game
and average over games that contain the category.

\paragraph{Target evaluability and conditional correctness.}
For each category $c$ and stage $s$ in
Table~\ref{tab:rf7-target-diagnosis}, let $N_c$ count submission--vector pairs,
$P_{c,s}$ count target passes, and $F_{c,s}$ count target errors.
The evaluable-target count is $E_{c,s}=P_{c,s}+F_{c,s}$:
\[
 \mathrm{ETR}_{c,s}=100\,\frac{E_{c,s}}{N_c},\qquad
 \mathrm{CTA}_{c,s}=100\,\frac{P_{c,s}}{E_{c,s}}.
\]
We pool records across all five models and applicable games, giving
each submission--vector pair equal weight. CTA uses the tests that
yielded a verdict at that stage and is defined when $E_{c,s}>0$.
For tests that yield a verdict without repair, we use the original submission.
The Original RF column uses the fixed test weights and equal-game mean.

\paragraph{Sensitivity to the repair model.}
We repeated prefix repair with Claude-Opus-5.5 and GLM-5.3-Flash,
keeping the target checker fixed. Across the three repair models,
mean RF ranged from 57.9 to 59.4 (Table~\ref{tab:repair-models}).
With GPT-6 Astra, GPT-6.1 Sol gained 33.0 RF points
and the other four models gained 34.8--37.6 points.

\begin{table}[!htb]
  \centering
  \small
  \caption{\textbf{Prefix repair on 500 submissions.}
  Scores are percentages.}
  \label{tab:repair-models}
  \setlength{\tabcolsep}{3pt}
  \begin{tabular*}{\columnwidth}{@{\extracolsep{\fill}}lrrr@{}}
    \toprule
    Repair model & RF & ETR & CTA \\
    \midrule
    No repair & \repairRFBefore & \repairETRBefore & \repairCTABefore \\
    \midrule
    GPT-6 Astra & \repairRFAfter & \repairETRAfter & \repairCTAAfter \\
    Claude-Opus-5.5 & 58.7 & 55.1 & 84.1 \\
    GLM-5.3-Flash & 57.9 & 54.6 & 83.8 \\
    \bottomrule
  \end{tabular*}
\end{table}

\begin{figure}[t]
  \centering
  \includegraphics[width=\columnwidth]{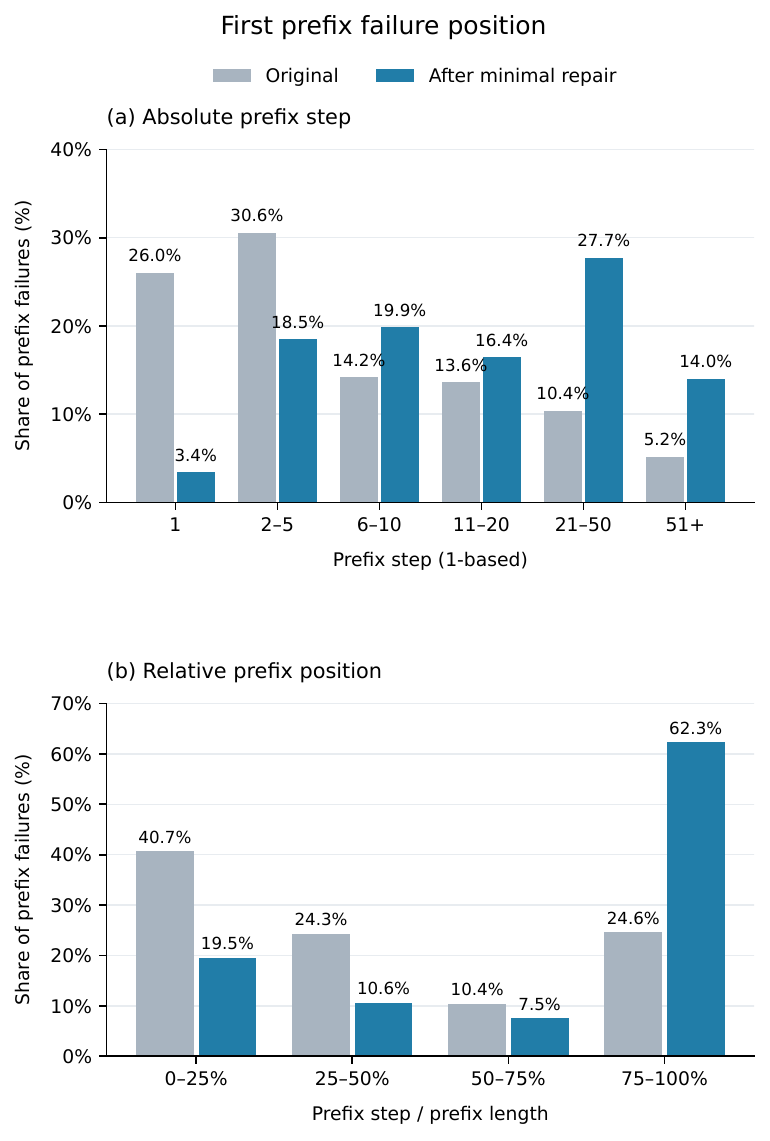}
  \caption{\textbf{First prefix failure positions before and after
minimal repair.}
(a) Absolute position of the first failure, using 1-based prefix
steps. (b) Failure position divided by the prescribed prefix length.
Bars show the distribution within each stage's included
prefix-failure records. After-repair results use vector-specific
diagnostic copies.}
  \label{fig:prefix-failure-position}
\end{figure}

\paragraph{First prefix failure position.}
\label{app:prefix-failure-position}
Figure~\ref{fig:prefix-failure-position} includes tests that first
fail during the prefix at each stage. We record the first failing
step and divide it by the prefix length to locate the failure
within the sequence.

Among these failures, the share at the first step falls from
26.0\% before repair to 3.4\% after repair. The share within the
first five steps falls from about 56.6\% to 21.9\%. The share in
the final quarter of the prefix rises from 24.6\% to 62.3\%.

\paragraph{Game complexity correlations.}
Table~\ref{tab:weight-score-correlation} uses stored, unrounded BGG weights
and, for each stage, the mean RF across the five models for each game.
The comparison uses the same 100 games and fixed original submissions,
with each game weighted equally. Before repair, RF uses the original
frozen-vector verdicts; after repair, it uses diagnostic replay verdicts.
Pearson $p$-values use the exact beta null distribution; Spearman $p$-values
use the asymptotic approximation and average ranks for ties. Both tests
are two-sided and test correlation against zero within each stage.

\section{Development Behavior Analysis}
\label{app:agent-behavior}
\label{sec:development-dynamics}
\label{sec:agent-behavior}

\begin{figure*}[!t]
  \centering
  \includegraphics[width=\textwidth]{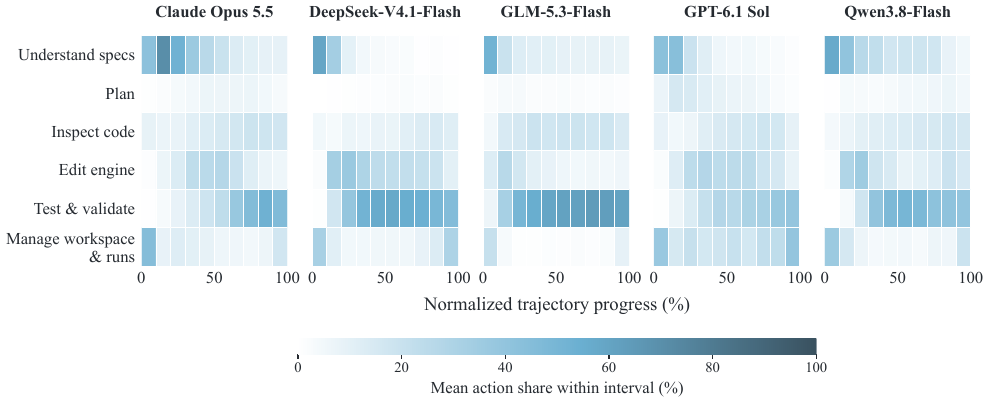}
  \caption{\textbf{Development actions across trajectory progress.}
  Each panel uses 100 games. Cells show equal-game mean action shares
  within ten intervals of recorded agent turns, using a shared color scale.
  GLM-5.3-Flash produces all primary behavior annotations, with
  DeepSeek-V4.1-Flash cross-validation and human spot-checks.}
  \label{fig:development-dynamics}
\end{figure*}

Figure~\ref{fig:development-dynamics} summarizes how agents allocate
observable development actions across trajectory progress.

\paragraph{Agents move from reading specifications to validation.}
Specification understanding accounts for 42.4\% to 59.1\% of actions
in the first interval. Testing and validation account for 39.7\% to
60.7\% in the final interval. Claude-Opus-5.5 devotes 70.8\% of actions in the
second interval to specification understanding. GLM-5.3-Flash devotes
over half its actions to testing and validation from the third interval
onward. GPT-6.1 Sol's planning share peaks at 15.9\% in the second
interval.

\paragraph{Cohort and annotation inputs.}
The behavior analysis contains 500 trajectories: one selected development
run for each of 100 games and five models. Behavior and score analyses use
separately fixed submission selections.

GLM-5.3-Flash labels visible assistant messages, tool arguments,
and recorded results with reasoning effort set to high.
We mask fields that identify the generating model or report its scores.
Long trajectories are divided at complete turns with neighboring context;
each action is counted once. Oversized image-read results are represented
by the operation, image metadata, and surrounding text.

\paragraph{Six-category codebook.}
\emph{Understand specs} covers reading game rules, interfaces, and resources,
plus visible interpretation of required behavior. \emph{Plan} covers
concrete future implementation or testing decisions. \emph{Inspect code}
covers reading or searching source and diagnosing implementation logic.
\emph{Edit engine} covers creating, changing, refactoring, and deleting
engine code. \emph{Test \& validate} covers validation code, test execution,
simulations, runtime probes, import checks, and static diagnostics.
\emph{Manage workspace \& runs} covers environment configuration,
dependencies, file organization, resource copying, and management of
running processes. Launching a test is validation; subsequent polling is
management. The categories describe observable development actions.

\paragraph{Action units.}
Counted actions consist of executed operations in the six categories and
substantive text that interprets rules, diagnoses code, or plans development.
One cohesive operation contributes one action; a tool call can contain
several distinct operations. Bulk edits count at the operation level.
Creating and immediately running one validation workflow contributes one
test action; a separate rerun contributes another. Failed attempts retain
their action category. Each action contributes once to the denominator.

\paragraph{Temporal aggregation.}
For recorded main-agent turn $t$ in a trajectory of $T$ turns, progress is
$(t-0.5)/T$. Ten equal intervals cover the recorded trajectory, including
its early endpoint when a run stops. Empty and excluded turns retain
their temporal position. For model $m$, game $g$, category $c$, and interval
$b$, let $n_{m,g,c,b}$ count annotated actions. The plotted share is
\[
 P_{m,c,b}=\frac{1}{|G_{m,b}|}\sum_{g\in G_{m,b}}
 \frac{n_{m,g,c,b}}{\sum_{c'}n_{m,g,c',b}},
\]
where $G_{m,b}$ contains games with at least one action in the interval.
This gives each contributing game equal weight.
All panels use a shared color scale for action shares.

\begin{table*}[t]
  \centering
  \small
  \caption{\textbf{Development-behavior annotation validation.}
  Model agreement, human inter-annotator agreement, and GLM--human
  accuracy and macro-F1.}
  \label{tab:development-behavior-validation}
  \setlength{\tabcolsep}{4pt}
  \renewcommand{\arraystretch}{1.12}
  \begin{tabularx}{\textwidth}{@{}>{\raggedright\arraybackslash}p{0.29\textwidth}*{3}{>{\centering\arraybackslash}X}@{}}
    \toprule
    Metric & Model cross-validation & \multicolumn{2}{c}{Human audit} \\
    \cmidrule(lr){2-2}\cmidrule(lr){3-4}
      & GLM--DeepSeek & Human--human & GLM--human \\
    \midrule
    Sample size & 1,200 & \multicolumn{2}{c}{300} \\
    Human annotators & -- & \multicolumn{2}{c}{2} \\
    Disagreements & 72 & 12 & 18 \\
    Agreement / accuracy (\%) & 94.0 & 96.0 & 94.0 \\
    Cohen's $\kappa$ & 0.93 & 0.95 & -- \\
    Macro-F1 & -- & -- & 0.93 \\
    \bottomrule
  \end{tabularx}
\end{table*}

\begin{figure*}[t]
  \centering
  \includegraphics[width=\textwidth]{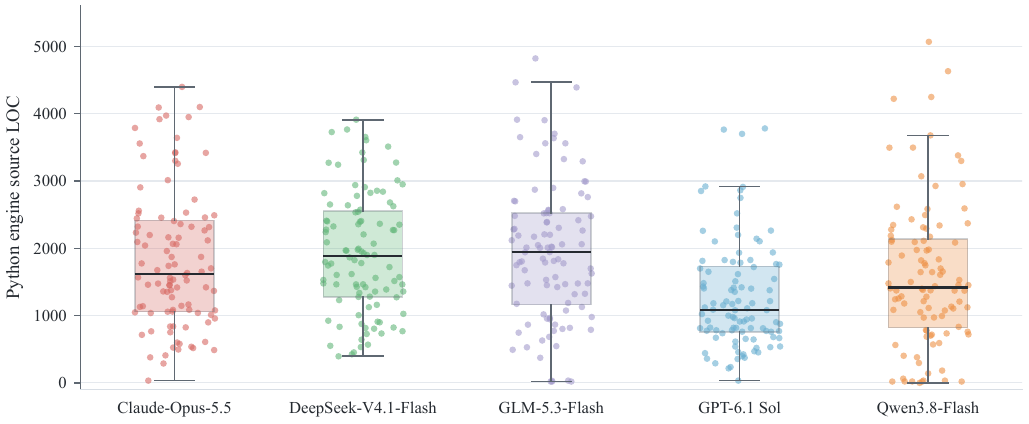}
  \caption{\textbf{Python engine source size.}
    One submission per model for each of 100 games (500 submissions across
    five models). Points show code lines;
    boxes show medians and interquartile ranges (IQR). Whiskers extend to
    observations within $1.5\times\mathrm{IQR}$.}
  \label{fig:engine-source-size}
\end{figure*}

\paragraph{Annotation checks.}
We check transcript coverage, action counts, category labels, and
the aggregation calculations. DeepSeek-V4.1-Flash independently
labels 1,200 segments stratified across the five generating models,
six behavior classes, and trajectory stages. Each segment has one
label. Two human annotators independently review a blinded subset
of 300 segments (Table~\ref{tab:development-behavior-validation}).
Model disagreements primarily involve \emph{Understand specs} versus \emph{Plan}, and
\emph{Inspect code} versus \emph{Edit engine}.

\begin{table*}[p]
  \centering
  \small
  \setlength{\tabcolsep}{6pt}
  \renewcommand{\arraystretch}{1.1}
  \caption{\textbf{Paired game-level bootstrap comparisons.}
    RF differences are in percentage points (A minus B), using all
    100 games and five runs per model per game. Intervals are
    pointwise 95\% percentile intervals from 10,000 shared game
    resamples.
    W/T/L counts games whose five-run mean is higher for A, tied,
    or higher for B; ties use a $10^{-9}$-point numerical tolerance.}
  \label{tab:paired-game-bootstrap}
  \begin{tabular}{@{}llrrr@{}}
    \toprule
    Model A & Model B & Mean difference & 95\% CI & W/T/L \\
    \midrule
    Claude & DeepSeek & -1.70 & $[-7.52,\,3.98]$ & 25/41/34 \\
    Claude & GLM & 3.56 & $[-3.10,\,10.34]$ & 33/44/23 \\
    Claude & GPT & -6.25 & $[-12.95,\,0.16]$ & 17/61/22 \\
    Claude & Qwen & 5.35 & $[-0.69,\,11.35]$ & 33/48/19 \\
    DeepSeek & GLM & 5.26 & $[1.39,\,9.25]$ & 44/41/15 \\
    DeepSeek & GPT & -4.55 & $[-10.87,\,1.88]$ & 21/42/37 \\
    DeepSeek & Qwen & 7.05 & $[1.55,\,12.78]$ & 40/42/18 \\
    GLM & GPT & -9.81 & $[-17.05,\,-2.74]$ & 17/42/41 \\
    GLM & Qwen & 1.78 & $[-3.61,\,7.10]$ & 30/42/28 \\
    GPT & Qwen & 11.59 & $[5.06,\,18.29]$ & 43/45/12 \\
    \bottomrule
  \end{tabular}
\end{table*}

\begin{figure*}[p]
  \centering
  \includegraphics[width=\textwidth]{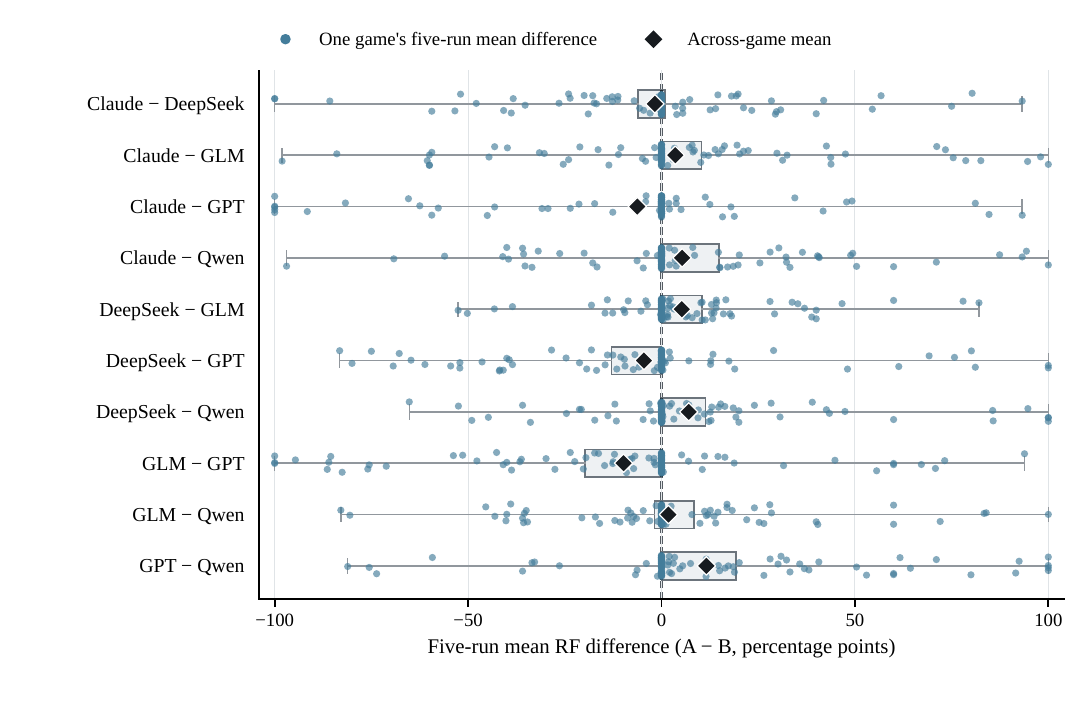}
  \caption{\textbf{Distribution of paired RF differences across games.}
  Each row contains all 100 games. Each point shows the difference
  between two models' five-run mean original-submission RF scores
  for one game (A minus B, in percentage points).
  Positive values favor the first model.
  Boxes summarize between-game variation through the median and
  interquartile range; whiskers span the minimum and maximum.
  Black diamonds mark equal-game mean differences.
  Vertical jitter separates points without changing RF differences.
  All pairs use the same games and frozen scoring conditions.}
  \label{fig:paired-game-differences}
\end{figure*}

\section{Engine Source Size}
\label{app:engine-source-size}

Figure~\ref{fig:engine-source-size} shows the size of 500 engines,
one submission per model and game. We count nonblank Python lines
in each engine after removing comments and docstrings. The count
includes any starter code retained in the submission.

\section{Paired Game-Level Bootstrap}
\label{app:paired-game-bootstrap}

\paragraph{Game-level score differences.}
The round-level SD in Table~\ref{tab:main-results} describes variation
across repeated evaluations of the same games. We use paired
bootstrap resampling~\citep{koehn2004statistical} to assess how model
comparisons vary with game composition.
The analysis uses the same 2,500 original-submission scores:
five runs for each of 100 games and five models.
RF follows the frozen-vector weighting defined in
Section~\ref{sec:evaluation-methodology}, with equal weight per game.
For models A and B, we average the five runs within each game
and compute the paired difference:
\begin{align}
  \bar Y_{m,g}
    &= \frac{1}{5}\sum_{r=1}^{5}\mathrm{RF}^{(r)}_g(m),
    \nonumber\\
  d_g^{A,B}
    &= \bar Y_{A,g}-\bar Y_{B,g},
    \nonumber\\
  \widehat\Delta_{A,B}
    &= \frac{1}{100}\sum_{g\in\mathcal G}d_g^{A,B}.
  \label{eq:paired-game-difference}
\end{align}
The estimate is the difference in five-round mean RF between
the two models. We resample whole games, retaining all five
runs for each model.

\paragraph{Resampling protocol.}
Each replicate draws 100 games with replacement and averages
$d_g^{A,B}$ for the same draw across all ten pairs. The five-run
means include zero scores and stay fixed during resampling.
We use 10,000 replicates and NumPy's PCG64 generator with
seed 20261011. Pointwise 95\% percentile intervals use the
2.5th and 97.5th percentiles with linear quantile interpolation,
without multiplicity adjustment.
These intervals summarize sensitivity to game composition,
complementing the round-level SDs in the main results.

\paragraph{Pairwise results.}
Table~\ref{tab:paired-game-bootstrap} reports all ten model pairs.
Claude, DeepSeek, GLM, GPT, and Qwen abbreviate Claude-Opus-5.5,
DeepSeek-V4.1-Flash, GLM-5.3-Flash, GPT-6.1 Sol, and Qwen3.8-Flash,
respectively. Pair order and A/B orientation follow alphabetical
model names.

Four pointwise intervals exclude zero, favoring GPT over GLM
and Qwen, and DeepSeek over GLM and Qwen.
The remaining six intervals span zero.
For example, GPT's mean advantage over DeepSeek is
4.55 percentage points, with a 95\% interval of $[-1.88,10.87]$.
Its mean advantage over Claude is 6.25 points, with an interval
of $[-0.16,12.95]$.

\paragraph{Variation across games.}
Figure~\ref{fig:paired-game-differences} shows the 100 game-level
differences for each pair. Every pair includes games favoring
each model, with ties on 41--61 games.
GPT, for example, has a higher five-run mean RF than DeepSeek
on 37 games, ties on 42, and scores lower on 21.

\FloatBarrier

\end{document}